\documentclass[%
 reprint,
 amsmath,amssymb,
 aps,
]{revtex4-2}

\usepackage{graphicx,lipsum}%
\usepackage{dcolumn}%
\usepackage{bm}%

\usepackage[bookmarks, colorlinks=true, urlcolor=blu, linkcolor=black, citecolor=blu]{hyperref}%
\usepackage{float}
\usepackage{cleveref} 
\usepackage{amsmath,amssymb,amsthm, braket,mathtools,bbm}
\usepackage[Tol, pgf]{colorblind}
\usepackage{tikz}
\usepackage{comment}
\definecolor{blu}{rgb}{0, 0, 1}
\usetikzlibrary{positioning, shapes.symbols, calc, automata, arrows,arrows.meta,quantikz, patterns,decorations.pathreplacing}

\theoremstyle{plain}

\theoremstyle{plain}
\newtheorem{theorem}{Theorem}
\newtheorem{lemma}{Lemma}
\newtheorem{corollary}{Corollary}
\newtheorem{proposition}{Proposition}

\Crefname{figure}{Fig.}{Figs.}

\newcommand{\cesaro}[1]{\left\langle #1\right\rangle}

\usepackage[textsize=footnotesize]{todonotes}
\usepackage[dvipsnames]{xcolor}
\definecolor{revisionblue}{HTML}{174CA0}

\newcounter{todocounter}
\begin{document}

\title{The Thermodynamic Value of Prediction with Quantum Memory}

\author{Franz Gerhold}
\email[Contact author: ]{Franz.Gerhold@uibk.ac.at}
\author{Lukas J. Fiderer}
\email[Contact author: ]{lukasjfiderer@gmail.com}
\affiliation{Universit\"{a}t Innsbruck, Institut f\"{u}r Theoretische Physik, Technikerstraße 21a, A-6020 Innsbruck, Austria}

\begin{abstract}
The second law of thermodynamics links a classical agent’s predictive information to its ability to extract work. To investigate this connection in the quantum regime,
we model the agent as a transducer that sequentially
processes correlated quantum systems and can retain
quantum information in memory. For transducers that thermalize their outputs, we show that, in units of $k_BT$, the gain in mean work value over optimal memoryless processing equals the quantum predictive information retained in memory, while the gap to the quantum optimum equals the quantum predictive information lost. The mean work value, given by the time-averaged decrease in nonequilibrium free energy, admits two operational interpretations involving learning followed by a single work-extraction step and sequential work extraction from parallel source–transducer pairs.
For a source encoding a symmetric binary Markov chain
in nonorthogonal pure qubit states, we analytically derive
the optimal mean work value achievable with classical memory.
This optimum is
attained by an adaptive Bayesian strategy that maximizes
predictive information about the next input at each step. We also find that one bit of classical memory suffices to attain this optimum.
Finally, we show that delaying the measurements of
this one-bit strategy by a single step allows a one-qubit
transducer to outperform every finite classical-memory
transducer, even though the source's temporal correlations
arise entirely from classical dynamics.
\end{abstract}

\maketitle

\newpage
\section{Introduction}
\label{sec:intro}
Determining the energetic limits of information
processing is a central goal of information
thermodynamics~\cite{landauer1961irreversibility,parrondo2015thermodynamics}. Remarkably, when agents use memory to process information over time, these energetic
limits become linked to their ability to learn,
predict, and adapt \cite{boyd2022thermodynamic,still2012thermodynamics,sartori2014thermodynamic}. This connection can be investigated using information engines, which draw on the ideas of Maxwell's demon
and Szilard's engine and can serve as minimal physical models of how agents process information sequentially \cite{maxwell1871theory,szilard1929entropieverminderung,mandal2012work,boyd2017leveraging}.
For example, in classical information engines which sequentially process correlated inputs, the second law makes the value of adaptation precise by relating the predictive information retained in memory to the optimal mean work per input~\cite{garner2017thermodynamics,boyd2018thermodynamics,fiderer2026information}.

A fundamental understanding of the thermodynamic value
of an agent's predictive abilities  requires accounting for quantum information in both inputs and memory
\cite{vinjanampathy2016quantum,rio2011thermodynamic,
del2016relative,cottet2017observing,zhang2025single}.
Developments towards such a quantum information thermodynamics \cite{oppenheim2002thermodynamical,zurek2003quantum,perarnau2015extractable,yada2025measuring,yada2026testing}  include
relations between the loss of correlations and reduced extractable
work~\cite{grimsmo2013quantum,loomis2020thermodynamically}, sequential work extraction protocols using
classical and quantum memory~\cite{huang2023engines,zambon2025quantum,huang2026time}, an entropy-rate bound on mean extractable work per input \cite{huang2023engines}, as well as experimental demonstrations \cite{cottet2017observing, zhang2025single}.

Here, we derive exact identities linking memory dynamics
to mean work extraction for agents modeled as transducers
that sequentially process quantum systems emitted by a source.
The results apply to arbitrary finite memories without
assuming stationarity.
We introduce the quantum predictive gap and quantum
predictive information to quantify, respectively, lost
predictive information and the work gain over memoryless
processing. These quantities also inform adaptive
work-extraction strategies with different planning horizons.
For perturbed-coin sources with classical latent dynamics
and quantum outputs, we show analytically that planning
just one step ahead is globally optimal among
classical-memory transducers and that a single bit
suffices to attain this optimum.
Finally, we show that by delaying the measurements of this optimal
strategy by a single step, a one-qubit transducer can
outperform every finite classical-memory transducer.

\begin{figure}
    \centering
   \begin{tikzpicture}[scale=0.6, yscale=-1,
     wire label/.style={font=\small,anchor=south,inner sep=.5pt}]
    \foreach \y in {-.75,1.25}{
      \draw[thick] (3,\y)--(15.90,\y);
      \draw[thick,dotted] (15.90,\y)--(17.25,\y);
    }
    \node[wire label] at (3.50,1.20) {$B^0$};
    \foreach \time in {0,1,2}{
      \pgfmathsetmacro{\sx}{4+4.40*\time}
      \pgfmathtruncatemacro{\nexttime}{\time+1}
      \draw[thick] (\sx+1,.25)--(\sx+2.10,.25);
      \draw[thick] (\sx+3.10,.25)--(\sx+4.0,.25);
      \draw[thick] (\sx+4.0,.05)--(\sx+4.0,.35);
      \draw[thick,rounded corners,fill=T-Q-PH3]
        (\sx,0) rectangle (\sx+1,1.50);
      \node at (\sx+.50,.75) {$\Phi$};
      \draw[thick,rounded corners,fill=T-Q-PH5]
        (\sx+2.10,-1) rectangle (\sx+3.10,.50);
      \node at (\sx+2.60,-.25) {$\Theta$};
      \node[wire label] at (\sx+.50,-.80) {$M^\time$};
      \node[wire label] at (\sx+2.60,1.20) {$B^\nexttime$};
      \node[wire label] at (\sx+1.55,.20) {$A^{\mathrm{in}}_\time$};
      \node[wire label] at (\sx+3.675,.20) {$A^{\mathrm{out}}_\time$};
      \draw[thick,color=T-Q-B0]
        (\sx+2.60,-1)--(\sx+2.85,-1.25);
      \node[text=T-Q-B0] (complement) at (\sx+3.50,-1.25) {$E_\time$};
      \draw[thick,color=T-Q-B0] (complement)--(\sx+2.85,-1.25);
    }
      
\end{tikzpicture}
    \caption{Source--transducer circuit. At every step $t$, the source map $\Phi$  emits $A_t^{\mathrm{in}}$
    	and updates its memory $B^t$.
    	The transducer map $\Theta$ transforms
    	$A_t^{\mathrm{in}}$ into $A_t^{\mathrm{out}}$
    	while updating its memory $M^t$.
    	Outputs $A_t^{\mathrm{out}}$ are discarded.
    	Gray systems $E_t$ are the complementary outputs
    	of a Stinespring isometry for $\Theta$.}
    \label{fig:schematic}
\end{figure}
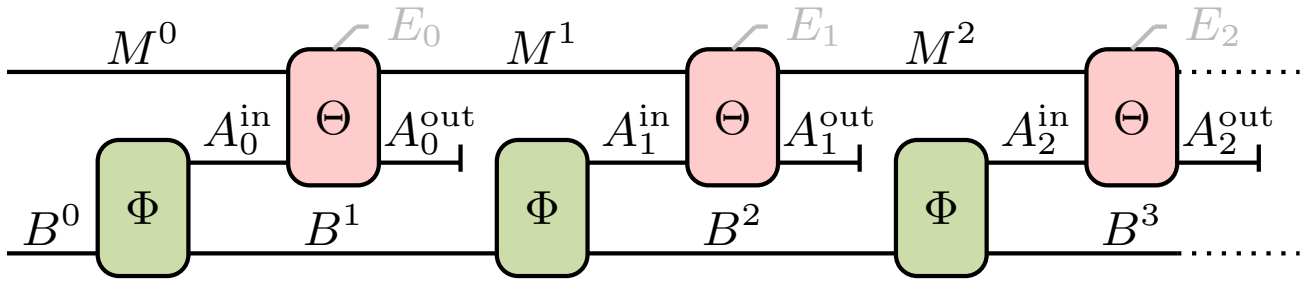

\smallskip
\noindent
\section{Setup}
\label{sec:setup}

\begin{figure*}
	\centering
	\input{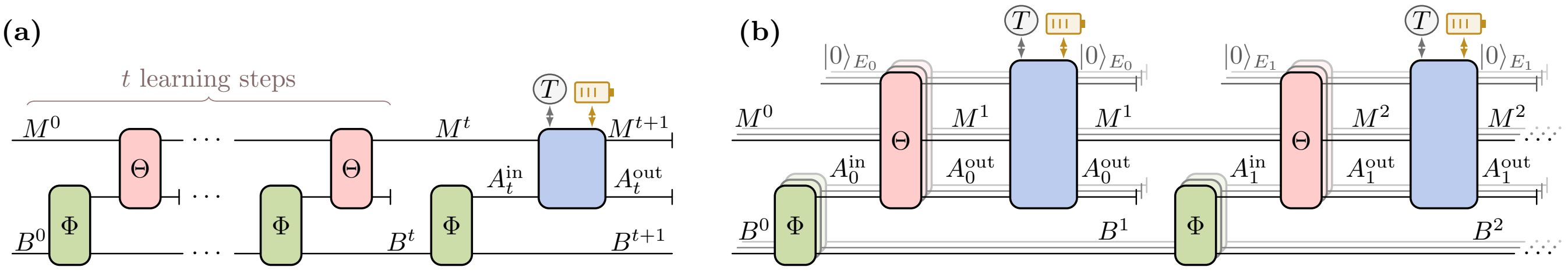}
	\caption{Two operational interpretations.
		(a) Learning followed by work extraction.
		After $t$ learning steps, a single work-extraction step
		(blue) using the state-transformation protocol of
		Ref.~\cite{skrzypczyk2014work} yields expected work
		approaching $w_t(\tau,\sigma)$. Averaging over extraction
times $t$ gives $w(\tau,\sigma)$.
		The protocol need not faithfully implement $\Theta$ but must
		 reproduce its output for the specified input
		$\rho_{M^tA_t^{\mathrm{in}}}$.
Learning costs are generally excluded, but suitable learning
protocols can be implemented at no work cost with sufficiently
large finite memory (Appendix~\ref{apx:learn_extract}).
		(b) Sequential work extraction with parallel independent source--transducer
		pairs (faded).
		At each step, local unitary dilations implement $\Theta$ (red)
		using pure ancillas $|0\rangle_{E_t}$.
		Collective conditional erasure (blue) extracts work while
		resetting the ancillas for reuse
		\cite{rio2011thermodynamic,faist2015minimal}.
		As $N\to\infty$, the extracted work per pair at step $t$
		approaches $w_t(\tau,\sigma)$ \cite{faist2018fundamental}. Subsequent time averaging gives $w(\tau,\sigma)$ (Appendix~\ref{apx:average_bound}).}
	\label{fig:operational-protocols}
\end{figure*}

A source emits a physical instance $A_t$ of a finite-dimensional system type $A$ at each time $t\in\mathbb{N}_0$. Such a source is defined by a family of states
\begin{align}
	\sigma \coloneqq \bigl\{\rho_{A_{0:n}}\bigr\}_{n\in\mathbb{N}_0},
\end{align}
where $\rho_{A_{0:n}}$ is the joint state of the first $n$
emitted systems $A_{0:n}\coloneqq A_0A_1\cdots A_{n-1}$, and for all $n\geq1$,
$\rho_{A_{0:n-1}}
=\operatorname{Tr}_{A_{n-1}}[\rho_{A_{0:n}}]$. The source is said to be \emph{finite} if its states can be
generated by repeatedly applying a fixed quantum channel to a
memory system $B$ of finite dimension $d_B$, initially in some state
$\rho_{B^0}$.
At step $t$, this fixed channel $\Phi$ transforms the source
memory $B^t$ into the emitted system $A_t$ and the updated
source memory $B^{t+1}$.

The systems $A_t$ emitted by the source are received by a
transducer, which processes and re-emits them.
We denote each system before and after processing by
$A_t^{\mathrm{in}}$ and $A_t^{\mathrm{out}}$, respectively.
A finite transducer model consists of a finite-dimensional
memory system $M$ with initial state $\rho_{M^0}$
and a fixed quantum channel $\Theta$, called the transition map.
Such a discrete-time transducer is defined by
\begin{align}
	\tau\coloneqq(\rho_{M^0},\Theta).
\end{align}
At step $t$, $\Theta$ jointly transforms the memory and input
$M^tA_t^{\mathrm{in}}$ into the updated memory and output
$M^{t+1}A_t^{\mathrm{out}}$.
Throughout, numerical subscripts distinguish physical
systems, such as the successive emissions $A_t$, whereas
numerical superscripts distinguish successive stages of
the evolving memories $B^t$ and $M^t$, as illustrated in
Fig.~\ref{fig:schematic}.

The physical implementation of a transducer has thermodynamic
consequences that depend on its transition map $\Theta$ and its initial state $\rho_{M^0}$, the states provided by the source, and the
thermodynamic assumptions in place.  To isolate the thermodynamic role of information
and correlations, we assume that the memory and input--output
systems have the same fully degenerate Hamiltonians before and
after each physical implementation of $\Theta$. We define the work value at step $t$ as
 the decrease in
nonequilibrium free energy, which reduces to
\begin{align}
	w_t(\tau,\sigma)
	\coloneqq
	H(M^{t+1}A_t^{\mathrm{out}})_{\rho'}
	-
	H(M^tA_t^{\mathrm{in}})_\rho,
	\label{eq:wt}
\end{align}
in units of $k_{\mathrm B}T$, where $k_{\mathrm B}$ is the
Boltzmann constant and $T$ the temperature of the thermal reservoir.
Here, $H(X)_\rho$ denotes the quantum entropy in nats, and
$\rho$ and $\rho'$ are the joint input and output states of the transducer's transition map $\Theta$ at time $t$,
determined by the source and transducer models.

We characterize the mean work value of a source $\sigma$
accessible to a transducer $\tau$ by
\begin{equation}
	w(\tau,\sigma)\coloneqq\cesaro{w_t(\tau,\sigma)}_t, \label{eq:mean_work_value}
\end{equation}
where, for any time-indexed quantity $f_t$,
$\cesaro{f_t}_t\coloneqq
\lim_{n\to\infty}n^{-1}\sum_{t=0}^{n-1}f_t$
denotes the time average whenever the limit exists. Adapting existing work-extraction protocols to the
source--transducer setting gives this mean work value
two operational interpretations
(\Cref{fig:operational-protocols}):
learning followed by a single work-extraction
step~\cite{skrzypczyk2014work}, and sequential work extraction
using independent source--transducer pairs in
parallel~\cite{faist2015minimal,faist2018fundamental}.
Both constructions apply to finite quantum sources and
transducers under the thermodynamic assumptions and work
accounting specified in Appendix~\ref{apx:work_value}. We also note that $w(\tau,\sigma)$ bounds the mean work
extracted in the related task of work extraction at every
step from a single source--transducer pair. Explicit sequential protocols saturating this bound are known only for specific classes of transducers \cite{huang2023engines,huang2026time}.

\smallskip
\noindent

\section{Work-Value Decomposition}
\label{sec:results}

Given a quantum source, we ask how much mean work value a transducer
	gains over memoryless processing through its quantum memory, and how much
	of the possible gain remains unused.  We therefore consider the maximum mean work value compatible with the transducer's memory dynamics. This maximum is achieved by replacing each output by an independent
	thermal state $\pi_A=I_A/d_A$ since this  preserves the original
	memory process while maximizing $H(M^{t+1}A_t^{\mathrm{out}})$
	in \cref{eq:wt} at every step. We call any transducer that thermalizes its outputs in this way,
	i.e., whose transition map has the form
	$X\mapsto\operatorname{Tr}_{A^{\mathrm{out}}}[\Theta(X)]\otimes\pi_A$,
	a \emph{thermalizing transducer}.

To state the result, we introduce two measures of predictive
	correlations. At step $t$, the correlations between the transducer's memory and the
	input it is about to process are quantified by their mutual information,
	which we call the \emph{quantum predictive information},
	\begin{equation}
		\operatorname{PI}_t(\tau,\sigma)
		\coloneqq I(A_t^{\mathrm{in}};M^t). \label{eq:predictive_information}
		\end{equation}
To quantify the predictive information lost, consider an enlarged memory
	consisting of the transducer's memory $M^t$, all past outputs
	$A_{0:t}^{\mathrm{out}}$, and the corresponding complementary outputs
	$E_{0:t}$ of a Stinespring isometry for $\Theta$
	(see \Cref{fig:schematic}). By the chain rule for mutual information, the resulting increase
in quantum predictive information about $A_t^{\mathrm{in}}$ is given by
the \emph{quantum predictive gap},
\begin{equation}
	\operatorname{PG}_t(\tau,\sigma)
	\coloneqq
	I\!\left(A_t^{\mathrm{in}};
	A_{0:t}^{\mathrm{out}}E_{0:t}\mid M^t\right).
	\label{eq:predictive_gap}
\end{equation}
It is independent of the chosen isometry and recovers the classical predictive gap in the classical
setting~\cite{fiderer2026information}
(see Appendix~\ref{app:pg-md}).

We denote the time averages of $\operatorname{PI}_t$ and
	$\operatorname{PG}_t$ by $\operatorname{PI}$ and $\operatorname{PG}$,
	respectively, and  $h(\bm A^{\mathrm{in}})$ is the input entropy rate.
\begin{theorem}[Work value of predictive memory]
	\label{thm:predictive-work}
	For any finite source $\sigma$ and finite thermalizing transducer $\tau$
	with independently initialized memories, the mean work value satisfies
	\begin{equation}
		w_{\mathrm{ml}}(\sigma) + \operatorname{PI}(\tau,\sigma)
		= w(\tau,\sigma)
		= w_{\star}(\sigma) - \operatorname{PG}(\tau,\sigma).
		\label{eq:predictive-work-balance}
	\end{equation}
The lower bound $w_{\mathrm{ml}}$ is the memoryless optimum,
and the upper bound $w_{\star}$ is the supremum over all finite
quantum transducers:
\begin{align}
	w_{\mathrm{ml}}(\sigma)
	&= \ln d_A - \cesaro{H(A_t^{\mathrm{in}})}_t,
	\label{eq:memoryless-optimum}\\
	w_{\star}(\sigma)
	&= \ln d_A - h(\bm A^{\mathrm{in}}).
	\label{eq:qq-supremum-main}
\end{align}

For thermalizing transducers $\tau_L$ storing the $L$ most recent inputs,
$w(\tau_L,\sigma)$ approaches $w_\star(\sigma)$ as $L\to\infty$, with
\begin{equation}
	\operatorname{PG}(\tau_L,\sigma) \leq \frac{2\ln d_B}{L+1},
	\label{eq:finite-window-work-bound}
\end{equation}
where $d_B$ is the source-memory dimension.
\end{theorem}

The work identities in \Cref{thm:predictive-work} follow from
isometric invariance, entropy chain rules, and the observation that boundary terms
vanish in the time average (Appendix~\ref{apx:proof_thm1}). The required convergence results are established in
Appendix~\ref{app:entropy-rate-convergence}.

\begin{figure}[t]
  \centering
  \begingroup%
\providecolor{revisionblue}{HTML}{174CA0}%
\definecolor{balanceInk}{HTML}{30454B}%
\definecolor{balanceInput}{HTML}{E8EFF2}%
\definecolor{balanceOutput}{HTML}{CADEEB}%
\definecolor{balanceWork}{HTML}{ACD2C0}%
\definecolor{balanceLocal}{HTML}{DCEEE4}%
\definecolor{balancePredict}{HTML}{90C5B0}%
\definecolor{balanceGate}{HTML}{FACBCB}%
\begin{tikzpicture}[x=1cm,y=.82cm,draw=balanceInk,text=balanceInk,
  font=\normalsize,line width=.45pt,every node/.style={inner sep=0pt},
  balance loss/.style={pattern=north east lines,pattern color=balanceInk!22}]
  \newcommand{\balanceBar}[5]{%
    \path[draw=balanceInk,#1] (#2,#4) rectangle (#3,#5);}
  \newcommand{\balanceTransducer}{%
    \path[draw=balanceInk,fill=balanceInput] (0,-.80) rectangle (1.20,1.17);
    \node[text=revisionblue] at (.60,.185) {$w_{\star}(\sigma)$};
    \path[draw=balanceInk,fill=balanceGate,rounded corners=2pt]
      (1.20,-.87) rectangle (1.50,1.24);
    \node at (1.35,.185) {$\tau$};}
  \balanceBar{fill=balanceWork}{1.50}{2.687723}{-.80}{.63}
  \balanceBar{fill=balanceLocal}{2.687723}{4.145}{-.80}{-.085}
  \balanceBar{fill=balancePredict}{2.687723}{4.145}{-.085}{.63}
  \balanceBar{balance loss}{1.50}{4.145}{.63}{1.17}
  \balanceTransducer
  \node at (2.0938615,-.085) {$w(\tau,\sigma)$};
  \node at (3.4163615,-.4425) {$w_{\mathrm{ml}}(\sigma)$};
  \node at (3.4163615,.2725) {$\operatorname{PI}$};
  \node at (2.8225,.90) {$\operatorname{PG}$};
\end{tikzpicture}%
\endgroup%
\caption{Schematic of the work-value decomposition in \Cref{thm:predictive-work}. Of the work value $w_\star(\sigma)$ available from the source (left),
	the thermalizing transducer $\tau$ realizes $w(\tau,\sigma)$ (green),
	leaving the quantum predictive gap $\operatorname{PG}$ (hatched) unused.
	The realized work consists of the memoryless optimum
	$w_{\mathrm{ml}}(\sigma)$ and the gain $\operatorname{PI}$ from quantum
	predictive information retained in memory
	[\cref{eq:predictive-work-balance}].}
  \label{fig:work-information-balance}
\end{figure}
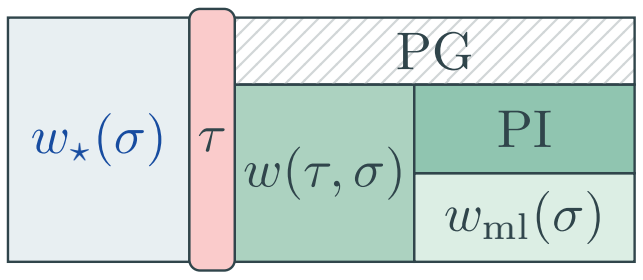
For a given source, $w_\star(\sigma)-w_{\mathrm{ml}}(\sigma)$ is the total
	gain available over memoryless processing. \Cref{fig:work-information-balance}
	shows how much of this gain a thermalizing transducer realizes
	($\operatorname{PI}$) and how much remains unused ($\operatorname{PG}$).
	Minimizing $\operatorname{PG}$ (or maximizing $\operatorname{PI}$) is therefore equivalent to maximizing the
	mean work value. In this way, \Cref{thm:predictive-work} extends the
	classical predictive memory-design principle~\cite{fiderer2026information,boyd2018thermodynamics}
	to quantum sources and transducers.

While thermalizing transducers suffice to optimize the mean work value
for a given source, we also derive a work-value decomposition for
transducers with arbitrary output processes.
Appendix~\ref{app:general-work-balance} decomposes the source's
optimal work value into the transducer's mean work value, the work
value remaining in the output stream, and the loss due to discarded
correlations. The nonnegativity of this loss yields the entropy-rate
bound of the quantum information-processing second law, previously
established for stationary processes~\cite{huang2023engines}.

\begin{figure*}[t]
  \centering
  \begin{minipage}[t]{0.29\textwidth}
    \centering
    \makebox[\linewidth][l]{\textbf{(a)}}\par\smallskip\vspace{-0.2cm}
    \parbox[c][1.65cm][c]{\linewidth}{\centering
    \makebox[\linewidth][c]{\begin{tikzpicture}[baseline=0pt]
      \input{Graphics/coin-circuit-layout.tikz.tex}
      \colorlet{povmInk}{Maroon!75!black}
      \draw[draw=povmInk,semithick,rounded corners=2.5pt,fill=T-Q-PH5!50!white]
        (.13,-.30) rectangle (2.66,.89);
      \node[anchor=north west,text=povmInk,font=\scriptsize,inner sep=0pt] at (.23,.845) {POVM};
      \coinMeter{meter}{(1.06,\coinInputY)}{1.66cm}{Helstrom}
      \node[coin gate,minimum width=.92cm] (update) at (2.00,\coinMemoryY) {Update};
      \coinRecordStraight{memory in}{update.west}
      \coinRecordStraight{update.east}{memory out}
      \draw[coin wire] (1.06,\coinMemoryY) -- (meter.north);
      \fill (1.06,\coinMemoryY) circle[radius=1.5pt];
      \draw[coin wire] (signal in) -- (meter.west);
      \coinRecordTurnUp{meter.east}{update.south}
    \end{tikzpicture}}}\par\smallskip\vspace{0.45cm}
    \makebox[\linewidth][l]{\textbf{(b)}}\par\smallskip\vspace{-0.2cm}
    \parbox[c][1.65cm][c]{\linewidth}{\centering
    \makebox[\linewidth][c]{\begin{tikzpicture}[baseline=0pt]
  \input{Graphics/coin-circuit-layout.tikz.tex}
  \coinMeter{read}{(.84,\coinMemoryY)}{1.03cm}{$Z$}
  \node[coin gate,minimum width=.73cm] (rotate) at (1.90,\coinInputY) {$R_m$};
  \draw[coin wire] (memory in) -- (read.west);
  \coinRecordTurnDown{read.east}{rotate.north}
  \path (read.east) -- (rotate.north |- read.east)
    node[midway,above=1pt,coin label] {$m$};
  \draw[coin wire] (signal in) -- (rotate.west);
  \draw[coin wire,rounded corners=2.2pt] (rotate.east) -- (2.48,\coinInputY)
    -- (2.48,\coinMemoryY) -- (memory out);
\end{tikzpicture}\unskip}}
  \end{minipage}\hfill
  \begin{minipage}[t]{0.31\textwidth}
     \makebox[\linewidth][l]{\textbf{(c)}}\par\smallskip
    \includegraphics[]{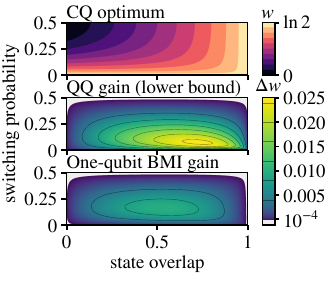}
  \end{minipage}\hfill
  \begin{minipage}[t]{0.38\textwidth}
    \centering
    \makebox[\linewidth][l]{\textbf{(d)}}\par\smallskip
    \includegraphics[]{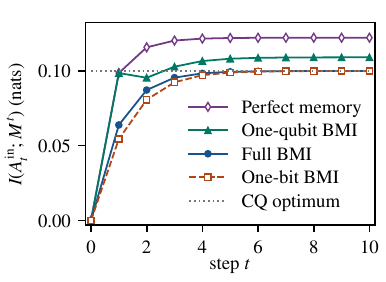}
  \end{minipage}
  \caption{
  Work extraction from perturbed-coin sources.
  (a) Bayesian maximum information (BMI) transducer.
The prior encoded in $M^t$ determines the Helstrom measurement.
The memory update combines Bayesian conditioning on
the measurement outcome with a prediction step to obtain
the next prior, stored in $M^{t+1}$.
  (b) One-qubit BMI transducer. The $Z$-basis readout $m$
of $M^t$ selects the rotation $R_m$ from the corresponding
Helstrom basis to the $Z$ basis. The rotated input becomes
$M^{t+1}$, whose readout at the next step implements
the selected Helstrom measurement.
  (c) Comparison of mean work values of CQ and QQ transducers in units of $k_{\mathrm B}T$
as functions of the switching probability $q$ and state overlap $\operatorname{tr}(\rho^{(0)}\rho^{(1)})$.
From top to bottom, the maps show
the CQ optimum, a lower bound on the advantage of the QQ optimum over the CQ optimum
(Appendix~\ref{apx:ER_bounds}), and the one-qubit BMI
advantage over CQ. 
  (d) Time evolution of the predictive information
$\operatorname{PI}_t\mathrel{=}I(A_t^{\mathrm{in}};M^t)$ for $q=0.12$ and
$\cos^2\theta=0.6$, with an initially unbiased coin
and fixed initial transducer memory states independent
of the source.
  Perfect memory retains the entire quantum
  input past $A_{0:t}^{\mathrm{in}}$. The vertical distance to this curve
  is the predictive gap $\operatorname{PG}_t$.
  Both classical BMI curves converge to the maximum
mean predictive information attainable by CQ
    transducers (dotted).}
  \label{fig:perturbed_coin_combined_comparison}
\end{figure*}

To quantify the thermodynamic advantage of retaining quantum
information in memory, we compare fully quantum (QQ) transducers
with the best classical--quantum (CQ) transducers $\mathcal{T}_{\mathrm{CQ}}$, whose memory $M^t$
is restricted to be classical for all $t$ (see Ref.~\cite{grimsmo2016quantum} for a related comparison in
	quantum predictive filtering).

Optimizing QQ or CQ transducers is generally challenging.
Two complementary ways to simplify the optimization
are to limit the memory dimension or the planning horizon. A natural planning criterion follows from
\cref{eq:predictive-work-balance}, which makes mean-work
maximization for thermalizing transducers equivalent to
maximizing the time average of the predictive information
$\operatorname{PI}_t$ defined in \cref{eq:predictive_information}.
An $n$-step planning criterion replaces this long-time
average by an average over the next $n$ inputs.
For $n=1$, the transducer chooses its memory update at
step $t$ to maximize $\operatorname{PI}_{t+1}$. However, a memory update that is optimal for predicting
the next input may discard information useful for
predicting later inputs.

We next derive an exact analytic solution for perturbed-coin
sources with quantum outputs and show that a one-step
planning horizon and one bit of classical memory suffice
for global CQ optimality.
\section{Perturbed-coin sources}
\label{sec:example}

A \emph{perturbed-coin source with quantum outputs} provides a minimal setting
to study how the distinguishability of quantum inputs affects
the thermodynamic value of predictive memory \cite{huang2023engines}. Its binary latent state follows the Markov dynamics
\begin{equation*}
  \begin{tikzpicture}[x=1cm,y=1cm,font=\small,>=stealth]
    \node[circle,draw,inner sep=1.6pt] (A) at (0,0) {$0$};
    \node[circle,draw,inner sep=1.6pt] (B) at (1.0,0) {$1$};
    \draw[->] (A) to[bend left=27] node[above,inner sep=1pt] {$q$} (B);
    \draw[->] (B) to[bend left=27] node[below,inner sep=1pt] {$q$} (A);
    \draw[->] (A) to[out=215,in=145,looseness=5] node[left,inner sep=1pt] {$1-q$} (A);
    \draw[->] (B) to[out=35,in=325,looseness=5] node[right,inner sep=1pt] {$1-q$} (B);
  \end{tikzpicture}
\end{equation*}
with switching probability $q$.
Each transition into state $i\in\{0,1\}$ emits the fixed
pure qubit state $\rho^{(i)}$, with overlap parametrized by
$\cos^2\theta=\operatorname{tr}(\rho^{(0)}\rho^{(1)})$. 
The perturbed coin source's latent state is initialized in the uniform stationary distribution.

For CQ transducers, the transition maps can be understood
as quantum instruments with classical outcomes encoded in
$M^{t+1}$~\cite{watrous2018theory}.
For thermalizing transducers, their quantum outputs are
fixed to independent maximally mixed states, so these
instruments are fully specified by POVMs on
$M^tA_t^{\mathrm{in}}$.
At step $t$, the one-step planning-horizon criterion therefore amounts to
maximizing the next-input predictive information
$\operatorname{PI}_{t+1}$ over these POVMs. Conditioned on the current memory value, this corresponds to the measurement optimization in the
definition of quantum discord (Appendix~\ref{apx:discord}).

For perturbed-coin sources, we show that a POVM maximizing
the next-input predictive information admits a Bayesian
interpretation, familiar from sequential work-extraction
protocols~\cite{huang2023engines,huang2026time}.
The next-input predictive information is maximized by
selecting the Helstrom measurement according to the
current Bayesian belief about the source's latent state. Each value of $M^t$ encodes
a Bayesian prior over the source's latent state  $B^{t+1}$ and selects the
corresponding Helstrom measurement on $A_t^{\mathrm{in}}$,
which minimizes the probability of misidentifying the
emitted state~\cite{helstrom1969quantum}.
The measurement outcome updates the prior by Bayes' rule.
Propagating the resulting posterior through the source's
known transition probabilities yields the prior for the
next input, encoded in $M^{t+1}$.
We call the strategy which applies this measurement and memory update at every step the \emph{Bayesian maximum information (BMI) strategy}
[Fig.~\ref{fig:perturbed_coin_combined_comparison}(a);
Appendix~\ref{apx:bmi}].

For perturbed-coin sources, this one-step strategy turns
out to achieve the globally optimal mean work value
for classical memory.
\begin{theorem}
    \label{thm:optimal_strategy}
   For a perturbed-coin source $\sigma$ with parameters
$q,\theta$ and distinct outputs, the maximum mean work
value achievable by CQ transducers is
\begin{equation}
  \max_{\tau\in\mathcal T_{\mathrm{CQ}}} w(\tau,\sigma)
  =\ln 2-H\!\left(
    u_F\rho^{(0)}+(1-u_F)\rho^{(1)}
  \right),
  \label{eq:cq-optimum}
\end{equation}
where
\begin{equation}
  u_F=\frac12+\frac12
  \sqrt{\frac{(1-2q)^2(1-\cos^2\theta)}
             {1-(1-2q)^2\cos^2\theta}}.
\end{equation}
The BMI strategy achieves this maximum mean work value. The maximum is attained by the \emph{one-bit BMI transducer},
which applies the BMI update rule to the fixed pair of priors
$(u_F,1-u_F)$ and $(1-u_F,u_F)$.
    \end{theorem}
Asymptotically, the BMI belief switches between
$(u_F,1-u_F)$ and $(1-u_F,u_F)$, with the measurement
outcome determining the more likely source state \footnote{For $q=0$, the belief settles on one of the two priors.
For $q=\tfrac12$, we have  $(u_F,1-u_F)=(1-u_F,u_F)=(\tfrac12,\tfrac12)$.}.
The one-bit BMI transducer encodes these two priors and
uses their Helstrom measurements from the first step onward.
For each value of the transducer's memory bit, the
conditional distribution of the source's latent state
converges to the corresponding encoded prior.
Thus, although the two BMI strategies may initially retain
different amounts of predictive information, they
achieve the same mean work value
[Fig.~\ref{fig:perturbed_coin_combined_comparison}(d)]. We note that for the one-bit BMI transducer, the learning stage in
\Cref{fig:operational-protocols}(a) can be implemented without work investment (Appendix~\ref{apx:learn_extract}).

The proof establishes a recursive entropy bound for arbitrary
adaptive CQ strategies and shows that the BMI strategy
saturates it, using the maximum-information property of the Helstrom measurement for two pure states \cite{levitin1995optimal}.
A separate convergence argument shows that the one-bit BMI
transducer attains the same optimum
(Appendix~\ref{apx:thm2}).

The one-bit BMI transducer also suggests a quantum extension,
the \emph{one-qubit BMI transducer}
[Fig.~\ref{fig:perturbed_coin_combined_comparison}(b)].
At each step, it measures its current memory qubit in a fixed
readout basis. The outcome selects the Helstrom measurement
prescribed by the one-bit BMI strategy for the current input.
It then rotates and stores the input as its new memory qubit,
so that reading out this qubit at the next step implements
the selected Helstrom measurement
(for details, see Appendix~\ref{apx:one-qubit-advantage}).
These delayed readouts reproduce the measurement statistics
of the one-bit BMI transducer. Before readout, however,
the quantum memory retains additional predictive
information about the next input.
By \cref{eq:predictive-work-balance}, this additional
predictive information, averaged over time, equals
the gain in mean work value over the one-bit BMI
transducer:
\begin{corollary}[One-qubit advantage]
	\label{cor:one-qubit-advantage}
	For a perturbed-coin source with $0<q<1$, $q\ne\tfrac12$,
	and $0<\cos^2\theta<1$, the thermalizing one-qubit BMI
	transducer attains a strictly larger mean work value
	than any finite CQ transducer.
\end{corollary}
Thus, increasing the classical memory size cannot compensate
for the loss of quantum predictive information.
The asymptotic priors obtained in \Cref{thm:optimal_strategy}
also allow us to evaluate the mean work value of the
one-qubit BMI transducer analytically.
\Cref{fig:perturbed_coin_combined_comparison}(c) compares
its advantage over the CQ optimum with a lower bound on
the advantage of unrestricted quantum memory, obtained by combining \cref{eq:qq-supremum-main} with the entropy-rate bounds in Appendix~\ref{apx:ER_bounds}.
The quantum advantage vanishes at the boundaries of the
plotted parameter region, where the inputs are either
perfectly distinguishable, identical, statistically
independent, or generated by a fixed latent state.
Throughout the interior, a single qubit suffices for a
strict advantage over CQ transducers, while  larger quantum memory can yield an even greater
advantage.

\Cref{fig:perturbed_coin_combined_comparison}(d) illustrates
how these work advantages arise from differences in
predictive information.
By \cref{eq:predictive-work-balance}, the time average
of each transducer's predictive information equals its advantage over memoryless processing.
The vertical distance to the perfect-memory curve
gives the predictive gap $\operatorname{PG}_t$.
By \cref{eq:predictive-work-balance}, its time average
quantifies the remaining potential for increasing
the mean work value by retaining more predictive
information.

\section{Discussion} \label{sec:discussion}

Our results identify a thermodynamic principle for
learning from quantum sources: maximizing the mean
work value requires retaining as much quantum
predictive information as possible, on average.
Restricting memory to classical records can fundamentally
limit extractable work, even when agents adapt their
measurements optimally.
Indeed, for perturbed-coin sources, a single qubit
can outperform arbitrarily large finite classical memories.
How agents can optimally exploit limited quantum
memory to retain predictive information remains
an open question.

Beyond prediction, agents can also influence
their future inputs.
Allowing feedback from the transducer to the source
would extend our framework to the interplay between
prediction and control, recently explored in the
classical setting \cite{fiderer2026information}.\newline

\section{Acknowledgments}
We thank Elias Kunze, whose numerical work during his master’s project in our group helped shape our formulation of the Bayesian maximum information strategy.
This research was funded in whole or in part by the Austrian Science Fund (FWF) [SFB BeyondC F7102, 10.55776/F71; WIT9503323, DOI: 10.55776/WIT9503323]. For open access purposes, the author has applied a CC BY public copyright license to any author accepted manuscript version arising from this submission. We gratefully acknowledge support from the European Union (ERC Advanced Grant, QuantAI, No. 101055129). The views and opinions expressed in this article are however those of the author(s) only and do not necessarily reflect those of the European Union or the European Research Council - neither the European Union nor the granting authority can be held responsible for them.

%\bibliography{mybib}


\appendix

\numberwithin{theorem}{section}
\numberwithin{lemma}{section}
\numberwithin{corollary}{section}
\numberwithin{proposition}{section}
\numberwithin{definition}{section}

\onecolumngrid

\clearpage
\section{On the Use of AI}

We began investigating the research questions motivating this paper
in autumn 2024 and the initial phase of the project was carried out
without generative AI. Contributions made without the use of generative AI include a proof
of \cref{lem:cvg-local-entropy}, a subsequent proof of \cref{prop:ER_bounds},
and the formulation and interpretation of the quantum predictive gap
together with the corresponding work identities for stationary processes.

In spring 2026, with limited involvement of
generative AI, we established the optimality of the BMI strategy
and showed that a one-bit implementation achieves the same
stationary distribution and asymptotic work extraction rate. We completed a first draft in July 2026.

In autumn 2026, when GPT-6 Astra became available to us via Codex, we used it to refine several proofs and expand the original scope of the paper.
The shorter proof of Corollary~\ref{lem:cvg-local-entropy}
presented here draws on results from the literature identified
with its help. With its assistance, we then used this corollary
to establish the entropy-rate and Ces\`aro convergence results
in Appendix~\ref{app:entropy-rate-convergence} without assuming
stationarity. GPT-6 Astra also helped us refine and extend our earlier proof of global BMI optimality and assisted with the proof of the one-qubit work advantage.

All mathematical results and arguments presented in this paper
were critically examined and independently assessed by the
authors. The authors take full responsibility for the correctness,
interpretation, and presentation of the results.

\section{Predictive gap and modularity dissipation}
\label{app:pg-md}

In this appendix, we establish the identities and literature
connections underlying the predictive gap and modularity dissipation.

Throughout the appendices, a \emph{finite source--transducer pair}
$(\sigma,\tau)$ consists of a finite source and a finite transducer
as defined in \Cref{sec:setup}, with fixed transition maps and
independently initialized memories,
$\rho_{B^0M^0}=\rho_{B^0}\otimes\rho_{M^0}$.
No stationarity is assumed.

We distinguish a system $X$ from its Hilbert space $\mathcal H_X$.
We write $\mathcal L(\mathcal H_X)$ for the linear operators on
$\mathcal H_X$ and $d_X=\dim\mathcal H_X$.
We also write $H(\rho_X)$ or $H(X)$ for $H(X)_\rho$ when the relevant state is clear from the system labels.

\subsection{Predictive gap}
\label{app:pg-identities}

\begin{corollary}
\label{cor:stinespring_independence}
The quantum predictive gap is independent of the choice of
Stinespring isometry.
\end{corollary}
\begin{proof}
	Choose a fixed Stinespring isometry for $\Theta$. Composing its first
	$t$ applications gives an isometry from
	$M^0A_{0:t}^{\mathrm{in}}$ to
	$M^tA_{0:t}^{\mathrm{out}}E_{0:t}$.
	By the conditional-mutual-information identity, the predictive gap defined in \cref{eq:predictive_gap} becomes
	\begin{align}
		\operatorname{PG}_t
		&=H(A_t^{\mathrm{in}}\mid M^t)
		-H(A_t^{\mathrm{in}}\mid
		M^tA_{0:t}^{\mathrm{out}}E_{0:t}).
	\end{align}
	Isometric invariance~\cite[Eq.~(7.2.105)]{khatri2020principles} of the two entropies defining the second
	conditional entropy gives
	\begin{align}
		H(A_t^{\mathrm{in}}\mid
		M^tA_{0:t}^{\mathrm{out}}E_{0:t})
		&=H(A_t^{\mathrm{in}}\mid M^0A_{0:t}^{\mathrm{in}})
		\nonumber\\
		&=H(M^0A_{0:t+1}^{\mathrm{in}})
		-H(M^0A_{0:t}^{\mathrm{in}})
		\nonumber\\
		&=H(M^0)+H(A_{0:t+1}^{\mathrm{in}})
		-H(M^0)-H(A_{0:t}^{\mathrm{in}})
		\nonumber\\
		&=H(A_t^{\mathrm{in}}\mid A_{0:t}^{\mathrm{in}}).
	\end{align}
	The penultimate equality uses independent initialization of the
	transducer memory $M^0$ and the source memory $B^0$. The source
	acts only on $B^0$ to generate the inputs, so
	$\rho_{M^0A_{0:t+1}^{\mathrm{in}}}=\rho_{M^0}\otimes
	\rho_{A_{0:t+1}^{\mathrm{in}}}$.
	
	Thus,
	\begin{equation}
		\operatorname{PG}_t
		=H(A_t^{\mathrm{in}}\mid M^t)
		-H(A_t^{\mathrm{in}}\mid A_{0:t}^{\mathrm{in}}).
		\label{eq:pg_derivation}
	\end{equation}
The right-hand side of \eqref{eq:pg_derivation} depends only
on the source and transducer, not on the chosen isometry,
which proves the claim.
\end{proof}

The mutual-information chain rule also gives
\begin{align}
  \operatorname{PG}_t
  &=I\!\left(A_t^{\mathrm{in}};
  M^tA_{0:t}^{\mathrm{out}}E_{0:t}\right)
  -I\!\left(A_t^{\mathrm{in}};M^t\right).
  \label{eq:pg-perfect-memory}
\end{align}
Thus it compares the predictive information retained by a
perfect-memory transducer with that retained in $M^t$.

\begin{theorem}
\label{thm:class_pred}
    For a classical source and a classical transducer, the quantum predictive gap in in \cref{eq:predictive_gap} in the main text
    reduces to the classical predictive gap
    \begin{equation}
    \label{eq:pg_class}
        \operatorname{PG}^\mathrm{C}_t\!\left( \tau, \sigma \right) =I\left(A^{\mathrm{in}}_t;A^{\mathrm{out}}_{0:t}A^{\mathrm{in}}_{0:t}\mid M^t\right),
    \end{equation}
    as introduced in \cite[Def.~4]{fiderer2026information}, with time indices
    adjusted to the present source--transducer convention.
\end{theorem}

\begin{proof}
   First, note that for the source--transducer setting, the classical predictive gap from \cref{eq:pg_class} may be rewritten as
    \begin{equation}
    \label{eq:pg_class_reduced}
        \operatorname{PG}^\mathrm{C}_t\!\left( \tau, \sigma \right) =I\left(A^{\mathrm{in}}_t;A^{\mathrm{in}}_{0:t}\mid M^t\right),
    \end{equation}
    since by $d$-separation, the transducer outputs carry no information relevant to future inputs beyond what is contained in previous inputs and the memory \cite[Supplemental Material, Sec.~F.4]{fiderer2026information}.
    By the definitions of conditional entropy and mutual information, we have
    \begin{equation}
        H(A^{\mathrm{in}}_t|M     ^{t})-H(A^{\mathrm{in}}_t|A^{\mathrm{in}}_{0:t})=I(A^{\mathrm{in}}_t;A^{\mathrm{in}}_{0:t})-I(A^{\mathrm{in}}_t;M     ^{t}).
    \end{equation}
    Then, as the initial memory state $M^0$ is uncorrelated with all systems on other registers, $I\!\left(A^{\mathrm{in}}_t;A^{\mathrm{in}}_{0:t}\right)=I\!\left(A^{\mathrm{in}}_t;A^{\mathrm{in}}_{0:t}M^0\right)$ holds. 
    A local channel can then be applied to $A^{\mathrm{in}}_{0:t}M^0$, mapping $M^0$ to $M^t$ without disturbing the classical systems $A^{\mathrm{in}}_{0:t}$. 
    The data processing inequality for local channels \cite[Sec.~7]{khatri2020principles} then gives us $I\!\left(A^{\mathrm{in}}_t;A^{\mathrm{in}}_{0:t}M^0\right)\geq I\!\left(A^{\mathrm{in}}_t;A^{\mathrm{in}}_{0:t}M^t\right)$.
    However, because conditioning cannot increase conditional entropy~\cite[Theorem~7.6]{khatri2020principles}, 
    \begin{equation}
    I(A^{\mathrm{in}}_t;A^{\mathrm{in}}_{0:t})=H(A^{\mathrm{in}}_t)_\rho-H(A^{\mathrm{in}}_t\mid A^{\mathrm{in}}_{0:t})_\rho\leq I(A^{\mathrm{in}}_t;A^{\mathrm{in}}_{0:t}M^t)=H(A^{\mathrm{in}}_t)_\rho-H(A^{\mathrm{in}}_t\mid A^{\mathrm{in}}_{0:t}M^t)_\rho
    \end{equation}
    also holds. 
    Thus we have $ H(A^{\mathrm{in}}_t|M     ^{t})-H(A^{\mathrm{in}}_t|A^{\mathrm{in}}_{0:t})=I\!\left(A^{\mathrm{in}}_t;A^{\mathrm{in}}_{0:t}M^t\right)-I\!\left(A^{\mathrm{in}}_t;M     ^{t}\right)=I\!\left(A^{\mathrm{in}}_t;A^{\mathrm{in}}_{0:t}\mid M^t\right)$. Noting correspondences to \cref{eq:pg_derivation}, we get that
    \begin{equation}
       I\!\left(  A^{\mathrm{in}}_t; A^{\mathrm{out}}_{0:t}E_{0:t} \mid M^t \right)_\rho=I\!\left(A^{\mathrm{in}}_t;A^{\mathrm{in}}_{0:t}\mid M^t\right)
    \end{equation}
    holds for classical sources and transducers.
    This is the desired statement.

\end{proof}

\subsection{Modularity dissipation}
\label{app:md-identities}

We define the \emph{quantum modularity dissipation} at step $t$ by
\begin{equation}
	\operatorname{MD}_t(\tau,\sigma)
	\coloneqq
	I\!\left(E_t;
	A_{0:t}^{\mathrm{out}}A_{t+1:\infty}^{\mathrm{in}}
	\mid M^{t+1}A_t^{\mathrm{out}}\right)_\rho
	\label{eq:md-definition}
\end{equation}
where $E_t$ is the complementary output of a Stinespring isometry
$M^tA_t^{\mathrm{in}}\to M^{t+1}A_t^{\mathrm{out}}E_t$
for $\Theta$ (see \Cref{fig:schematic}).
This isometry preserves the quantum mutual information $I$
between the processed systems and the untouched past outputs
and future inputs
$A_{0:t}^{\mathrm{out}}A_{t+1:\infty}^{\mathrm{in}}$.
By the chain rule $I(X;Y\mid Z)=I(XZ;Y)-I(Z;Y)$,
$\operatorname{MD}_t$ measures exactly how much $\Theta$
reduces these correlations by discarding $E_t$.
\emph{Modularity} refers to the fact that $\Theta$ acts
only on the memory and current input, even though they may be
correlated with the rest of the process.

Fix $t\ge0$ and a finite-dimensional Stinespring isometry of
$\Theta$, with complementary output $E_t$.
For each finite future cutoff $N\ge t+1$, define
\begin{equation}
	\operatorname{MD}_t^{(N)}
	\coloneqq I\!\left(E_t;
	A_{0:t}^{\mathrm{out}}A_{t+1:N}^{\mathrm{in}}
	\mid M^{t+1}A_t^{\mathrm{out}}\right).
	\label{eq:md-finite-definition}
\end{equation}
All quantities are evaluated after the transducer's step $t$.

Abbreviate the processed input, processed output, and untouched
systems by
\begin{equation}
  X=M^tA_t^{\mathrm{in}},\qquad
  Y=M^{t+1}A_t^{\mathrm{out}},\qquad
  Z=A_{0:t}^{\mathrm{out}}A_{t+1:N}^{\mathrm{in}}.
  \label{eq:md-registers}
\end{equation}
Quantities involving $X$ refer to the state before the transition;
those involving $Y$ or $E_t$ refer to the state after it.
The Stinespring isometry $X\to YE_t$ preserves mutual information
with $Z$. The mutual-information chain rule therefore gives
\begin{align}
  \operatorname{MD}_t^{(N)}
  &=I(E_t;Z\mid Y)\nonumber\\
  &=I(YE_t;Z)-I(Y;Z)\nonumber\\
  &=I(X;Z)-I(Y;Z).
  \label{eq:md-mi-loss}
\end{align}
This expression is independent of the chosen isometry and
quantifies the correlations with the untouched systems discarded
by $\Theta$. Expanding the two mutual informations cancels
the unchanged entropy $H(Z)$ and yields
\begin{equation}
  \operatorname{MD}_t^{(N)}
  =H(X)-H(Y)+H(YZ)-H(XZ).
  \label{eq:md-entropy-difference}
\end{equation}

Equation~\eqref{eq:md-mi-loss} appears in  Ref.~\cite[Eq.~(4)]{loomis2020thermodynamically}.
For classical sources and transducers, it reduces to the
classical modularity dissipation of
Ref.~\cite[Eq.~(8)]{boyd2018thermodynamics}.

\emph{Existence of the infinite-future limit.}
Increasing $N$ adds the next unprocessed input
$A_N^{\mathrm{in}}$; tracing out this additional input recovers
the state used for cutoff $N$.
The conditional-mutual-information chain rule therefore gives
\begin{align}
	\operatorname{MD}_t^{(N+1)}
	&=\operatorname{MD}_t^{(N)} + I\!\left(E_t;A_N^{\mathrm{in}}\mid
	M^{t+1}A_t^{\mathrm{out}}
	A_{0:t}^{\mathrm{out}}A_{t+1:N}^{\mathrm{in}}\right).
\end{align}
The additional term is nonnegative by strong subadditivity
\cite[Theorem~7.6]{khatri2020principles}. Hence
$\operatorname{MD}_t^{(N)}$ is nondecreasing in $N$.

Furthermore, the conditional-mutual-information and entropy bounds
\cite[Proposition~7.9(2), Eq.~(7.2.108)]{khatri2020principles} imply
\begin{equation}
	0\le\operatorname{MD}_t^{(N)}
	\le 2H(E_t)\le2\ln d_E.
\end{equation}
The upper bound is independent of $N$, since the complementary
system $E_t$ is fixed. Thus the sequence is nondecreasing and
bounded, so the limit
\begin{equation}
  \operatorname{MD}_t(\tau,\sigma)
  \coloneqq\lim_{N\to\infty}\operatorname{MD}_t^{(N)}
  \label{eq:cvg-md-limit}
\end{equation}
exists. This is the precise meaning of the infinite-future
expression in \eqref{eq:md-definition}. Each finite-cutoff
quantity is independent of the chosen Stinespring isometry
by \eqref{eq:md-mi-loss}, and hence so is its limit.

\section{Convergence results for finite quantum sources and transducers}
\label{app:entropy-rate-convergence}

In this appendix, we prove existence of the entropy rates and Ces\`aro means used in
the main text. 

We use the setup and notation of Appendix~\ref{app:pg-md}.

\subsection{Results imported from the literature}

We use the following standard results without reproducing their proofs.

\begin{enumerate}
\item \emph{Uniform convergence of equicontinuous averages.}
Let $K$ be a compact metric space with distance function $d$,
let $T:K\to K$ be continuous, and let $g:K\to\mathbb R$ be continuous. If the functions
\begin{equation}
  G_n(x)\coloneqq\frac1n\sum_{t=0}^{n-1}g(T^t(x))
\end{equation}
are equicontinuous, then they converge uniformly on $K$
\cite[Ch.~1, Theorem~2.6]{krengel1985ergodic}.
Here $T^0=\operatorname{id}$ and $T^t$ denotes $t$ successive
applications of $T$. Equicontinuity means that, for every
$\varepsilon>0$, there is a $\delta>0$ such that
$d(x,y)<\delta$ implies $|G_n(x)-G_n(y)|<\varepsilon$
for all $n\ge1$.

\item \emph{Data processing for trace distance (contractivity).}
For any quantum channel $\mathcal N$ and any two states $\eta,\eta'$
on its input system,
\begin{equation}
  \|\mathcal N(\eta)-\mathcal N(\eta')\|_1
  \le\|\eta-\eta'\|_1,
  \label{eq:cvg-trace-contractivity}
\end{equation}
where $\|Z\|_1\coloneqq\operatorname{Tr}\sqrt{Z^\dagger Z}$
\cite[Theorem~6.3, Eq.~(6.1.9)]{khatri2020principles}.

\item We use the following entropy identities and inequalities:
 \begin{align}
	0&\le H(X)\le\ln d_X,
	\label{eq:cvg-entropy-bounds}\\
	H(XY\mid Z)&=H(X\mid Z)+H(Y\mid XZ),
	\label{eq:cvg-chain}\\
	I(X;YZ\mid W)&=I(X;Y\mid W)+I(X;Z\mid WY),
	\label{eq:cvg-cmi-chain}\\
	H(X\mid Z)-H(X\mid YZ)&=I(X;Y\mid Z)\ge0,
	\label{eq:cvg-ssa}\\
	I(X;Y\mid Z)&\le2\min\{H(X),H(Y)\},
	\label{eq:cvg-cmi-bound}\\
	I(X;\mathcal N(Y))&\le I(X;Y),
	\label{eq:cvg-dpi}\\
	I(X;Y)&\le2H(X),\label{eq:cvg-mi-bound}\\
	-\ln d_X&\le H(X\mid Y)\le\ln d_X.
	\label{eq:cvg-conditional-bounds}
\end{align}
Here $\mathcal N$ is any quantum channel acting on $Y$, and
$I(X;\mathcal N(Y))$ is evaluated on
$(\operatorname{id}_X\otimes\mathcal N)(\rho_{XY})$.
Equation~\eqref{eq:cvg-entropy-bounds} gives the entropy bounds
\cite[Eqs.~(7.2.107)--(7.2.108)]{khatri2020principles};
\eqref{eq:cvg-chain} is the conditional-entropy chain rule
\cite[Eq.~(7.2.110)]{khatri2020principles};
\eqref{eq:cvg-cmi-chain} is the conditional-mutual-information
chain rule, which follows from \eqref{eq:cvg-chain};
\eqref{eq:cvg-ssa} is data processing for conditional entropy under
discarding $Y$ from the conditioning system $YZ$ (strong subadditivity)
\cite[Theorem~7.6]{khatri2020principles};
\eqref{eq:cvg-cmi-bound} bounds conditional mutual information
\cite[Proposition~7.9(2)]{khatri2020principles};
and \eqref{eq:cvg-dpi} is data processing for mutual information
under a local channel
\cite[Proposition~7.9(7)]{khatri2020principles}.

The mutual-information bound \eqref{eq:cvg-mi-bound} follows from
\eqref{eq:cvg-cmi-bound} with a trivial conditioning system.
The conditional-entropy bounds \eqref{eq:cvg-conditional-bounds} follow
from $H(X\mid Y)=H(X)-I(X;Y)$, \eqref{eq:cvg-mi-bound},
\eqref{eq:cvg-entropy-bounds}, and $I(X;Y)\ge0$.
We also use isometric invariance of entropy
\cite[Eq.~(7.2.105)]{khatri2020principles} and its continuity on every
finite-dimensional state space~\cite[Theorem~1]{audenaert2007sharp}.
\end{enumerate}

\subsection{Ces\`aro means on fixed-dimensional systems}

\begin{corollary}[Ces\`aro convergence of continuous state functions]
  \label{lem:cvg-local-entropy}
  Let $\mathcal E$ be a quantum channel on a finite-dimensional system $C$.
  For every continuous real-valued function $f$ on the state space of $C$,
  the averages
  \begin{equation}
    F_n(\eta)\coloneqq\frac1n\sum_{t=0}^{n-1}
    f(\mathcal E^t(\eta))
    \label{eq:cvg-continuous-mean}
  \end{equation}
  converge uniformly in the initial state $\eta$.
\end{corollary}

\begin{proof}
  The state space is compact, so $f$ is uniformly continuous.
  Given $\varepsilon>0$, choose $\delta>0$ such that
  $\|\eta-\eta'\|_1<\delta$ implies
  $|f(\eta)-f(\eta')|<\varepsilon$.
  Every iterate $\mathcal E^t$, including $\mathcal E^0=\operatorname{id}$,
  is a quantum channel. Thus \eqref{eq:cvg-trace-contractivity} gives
  \begin{equation}
    \|\mathcal E^t(\eta)-\mathcal E^t(\eta')\|_1
    \le\|\eta-\eta'\|_1<\delta
  \end{equation}
  for all $t\ge0$ whenever $\|\eta-\eta'\|_1<\delta$. Consequently,
  \begin{equation}
    |F_n(\eta)-F_n(\eta')|
    \le\frac1n\sum_{t=0}^{n-1}
    |f(\mathcal E^t(\eta))-f(\mathcal E^t(\eta'))|
    <\varepsilon
  \end{equation}
  for all $n\ge1$. Hence the averages are equicontinuous.
  Since $\mathcal E$ is continuous by
  \eqref{eq:cvg-trace-contractivity}, the imported uniform-convergence
  theorem applies. In particular, this includes entropy averages by taking
  $f(\eta)=H(\mathcal R(\eta))$ for any quantum channel $\mathcal R$
  with finite-dimensional output: both $\mathcal R$ and $H$ are continuous.
\end{proof}

\subsection{Entropy rates and finite predictive windows}

\begin{lemma}[Entropy rate of a finite source]
	\label{lem:cvg-finite-source}
	Let $A$ and $B$ be finite-dimensional, let
	$\Phi:\mathcal L(\mathcal H_B)\to\mathcal L(\mathcal H_A\otimes\mathcal H_B)$ be a fixed
	quantum channel, and let $\eta$ be any initial state on $B$.
	For the source generated by repeated applications of $\Phi$, the
	entropy rate
	\begin{equation}
		h(\bm A)=\lim_{n\to\infty}\frac{H(A_{0:n})}{n}
		\label{eq:cvg-source-rate}
	\end{equation}
	exists. 
	Further, for each integer $L\ge0$, the mean
	\begin{equation}
		c_L\coloneqq
		\cesaro{H(A_t\mid A_{\max(0,t-L):t})}_t
		\label{eq:cvg-window-mean}
	\end{equation}
	exists. These means converge to the entropy rate,
	\begin{equation}
		\lim_{L\to\infty}c_L=h(\bm A),
	\end{equation}
	with the bound
	\begin{equation}
		0\le c_L-h(\bm A)\le\frac{2\ln d_B}{L+1}.
		\label{eq:cvg-window-rate-bound}
	\end{equation}
\end{lemma}

\begin{proof}
	\emph{$c_L$ existence.}
	Let $\mathcal E$ be the channel on the source memory obtained
	by applying $\Phi$ and discarding the emitted system.
	Starting from $\eta$, the reduced source-memory state after
	$s$ emissions is therefore
	$\rho_{B^s}=\mathcal E^s(\eta)$ for every $s\ge0$.

Let $\mathcal R_r$ be the channel that generates $r$ successive
outputs by repeated application of $\Phi$ and discards the
final source memory. For $r=0$, $\mathcal R_0 = \operatorname{Tr}_{B}$.
Since future emissions depend only on the current source memory,
\begin{equation}
	\rho_{A_{s:s+r}}
	=\mathcal R_r(\mathcal E^s(\eta)).
	\label{eq:cvg-block-state}
\end{equation}
	
	For fixed $L$, put
	\begin{equation}
		q_t^{(L)}=H(A_t\mid A_{\max(0,t-L):t}).
	\end{equation}
For $t\ge L$, write $s=t-L$. Then
\begin{equation}
	q_{s+L}^{(L)}
	=H\!\left(\mathcal R_{L+1}(\mathcal E^s(\eta))\right)
	-H\!\left(\mathcal R_L(\mathcal E^s(\eta))\right).
	\label{eq:cvg-window-local}
\end{equation}
The right-hand side is a continuous function of
$\mathcal E^s(\eta)$, so its Ces\`aro mean with respect to $s$
exists by Corollary~\ref{lem:cvg-local-entropy}.
Adding the initial $L$ terms does not affect Ces\`aro convergence, since $|q_t^{(L)}|\le\ln d_A$
by \eqref{eq:cvg-conditional-bounds}. Thus, the sequence
\begin{equation}
	c_{L,n}\coloneqq\frac1n\sum_{t=0}^{n-1}q_t^{(L)}
\end{equation}
converges as $n\to\infty$. Its limit is precisely the mean
$c_L$ defined in \eqref{eq:cvg-window-mean}.
	
\emph{Correlations across a temporal cut.}
For integers $0\le a<b$, let $P=A_{0:a}$ denote the past block
and $F=A_{a:b}$ the finite future block relative to the temporal cut at $a$.
At this cut, the source has a joint state $\rho_{PB^a}$.
Generating the future block from the source memory gives
\begin{equation}
	\rho_{PF}
	=\bigl(\operatorname{id}_P\otimes\mathcal R_{b-a}\bigr)
	(\rho_{PB^a}).
\end{equation}
Data processing \eqref{eq:cvg-dpi} and the bounds
\eqref{eq:cvg-mi-bound} and \eqref{eq:cvg-entropy-bounds}
therefore imply
\begin{equation}
	I(P;F)
	\le I(P;B^a)
	\le2H(B^a)
	\le2\ln d_B.
	\label{eq:cvg-source-cut}
\end{equation}
	
\emph{The finite-window error.}
For fixed $L\ge0$, define the $L$-step window error at time $t$ by
\begin{equation}
	g_t^{(L)}
	\coloneqq
	H(A_t\mid A_{\max(0,t-L):t})
	-H(A_t\mid A_{0:t}).
	\label{eq:cvg-window-gap}
\end{equation}
We have $g_t^{(L)}\ge0$ by strong subadditivity.

To bound the accumulated error over the first $n$ outputs,
fix $n\ge1$ and partition $[0,n)$ into consecutive blocks
of length $L+1$, with a possibly shorter final block.
Let $[a,b)$ be any of these blocks.
For each $a\le t<b$, all outputs that precede $t$ within the block
lie in the conditioning window $A_{\max(0,t-L):t}$.
Strong subadditivity therefore gives
\begin{equation}
	H(A_t\mid A_{\max(0,t-L):t})
	\le H(A_t\mid A_{a:t}).
\end{equation}
Subtracting $H(A_t\mid A_{0:t})$ and summing over the block yields
\begin{align}
	\sum_{t=a}^{b-1}g_t^{(L)}
	&\le
	\sum_{t=a}^{b-1}
	\left[
	H(A_t\mid A_{a:t})-H(A_t\mid A_{0:t})
	\right]
	\label{eq:cvg-block-gap-first}\\
	&=H(A_{a:b})-H(A_{a:b}\mid A_{0:a})
	\nonumber\\
	&=I(A_{a:b};A_{0:a})
	\le2\ln d_B,
	\nonumber
\end{align}
where the first equality follows from the entropy chain rule
and the final inequality from \eqref{eq:cvg-source-cut}.

In the first block, $t\le L$, so the conditioning window
contains the entire available past and $g_t^{(L)}=0$.
There are
$\lceil n/(L+1)\rceil-1=\lfloor(n-1)/(L+1)\rfloor$
remaining blocks. Summing their contributions gives
\begin{equation}
	0\le\sum_{t=0}^{n-1}g_t^{(L)}
	\le2\ln d_B
	\left\lfloor\frac{n-1}{L+1}\right\rfloor.
	\label{eq:cvg-finite-window-error}
\end{equation}

	\emph{Existence of the entropy rate.}
	Write
	$b_n=\frac{H(A_{0:n})}{n}$.
The entropy chain rule gives
$H(A_{0:n})=\sum_{t=0}^{n-1}H(A_t\mid A_{0:t})$, so
	\begin{equation}
		c_{L,n}-b_n=\frac1n\sum_{t=0}^{n-1}g_t^{(L)}. \label{eq:cLn-bn-difference}
	\end{equation}
	Since
	$n^{-1}\lfloor(n-1)/(L+1)\rfloor\le1/(L+1)$, \eqref{eq:cLn-bn-difference} together with
	\eqref{eq:cvg-finite-window-error} imply, for every $n\ge1$,
	\begin{equation}
		c_{L,n}-\frac{2\ln d_B}{L+1}
		\le b_n\le c_{L,n}.
	\end{equation}
	We have already proved $c_{L,n}\to c_L$.
	Also, \eqref{eq:cvg-entropy-bounds} gives
	$0\le b_n\le\ln d_A$, so its liminf and limsup are finite.
	Taking these limits gives
	\begin{equation}
		c_L-\frac{2\ln d_B}{L+1}
		\le\liminf_{n\to\infty}b_n
		\le\limsup_{n\to\infty}b_n
		\le c_L.
	\end{equation}
	Their difference is thus at most $2\ln d_B/(L+1)$ for
	every $L\ge0$. Letting $L\to\infty$ makes this bound zero.
	Hence $b_n$ converges; denote its limit by $h(\bm A)$.
	Taking $n\to\infty$ in the same inequalities now gives
	\begin{equation}
		c_L-\frac{2\ln d_B}{L+1}\le h(\bm A)\le c_L,
	\end{equation}
	which is \eqref{eq:cvg-window-rate-bound}. Finally, letting $L\to\infty$ in
	\eqref{eq:cvg-window-rate-bound} gives
	$c_L\to h(\bm A)$.
\end{proof}

\subsection{Application to source--transducer dynamics}

\begin{corollary}
  \label{cor:cvg-work-and-rates}
  For any finite source--transducer pair $(\sigma,\tau)$,
  the mean work value $w(\tau,\sigma)=\cesaro{w_t(\tau,\sigma)}_t$
  and the entropy rates
  $h(\bm A^{\mathrm{in}})$ and $h(\bm A^{\mathrm{out}})$ exist.
  The means of the local conditional entropies
  $H(A_t^{\mathrm{in}}\mid M^t)$ and
  $H(A_t^{\mathrm{out}}\mid M^{t+1})$ also exist.
\end{corollary}

\begin{proof}
Let $\mathcal K$ be the channel on the joint memory $BM$ obtained
by one complete source--transducer step and discarding the emitted
output. Its state before step $t$ is $\xi_t=\mathcal K^t(\xi_0)$.
The local states $\rho_{M^tA_t^{\mathrm{in}}}$ and
$\rho_{M^{t+1}A_t^{\mathrm{out}}}$ are obtained from $\xi_t$ by fixed
channels: apply the source map or the complete source--transducer
step, respectively, and discard $B$.
Their joint and conditional entropies are continuous functions of
$\xi_t$, so their Ces\`aro means exist by
Corollary~\ref{lem:cvg-local-entropy}.
Since $w_t$ is the difference of the two joint entropies in
\eqref{eq:wt}, its mean $w(\tau,\sigma)$ also exists.

The input and output processes are finite sources with generating
memories $B$ and $BM$, respectively. Their entropy rates therefore
exist by Lemma~\ref{lem:cvg-finite-source}.
\end{proof}

\subsection{Predictive-gap convergence}

\begin{corollary}
	\label{cor:cvg-pg}
	For any finite source--transducer pair $(\sigma,\tau)$,
	the mean predictive gap exists and equals
	\begin{equation}
		\operatorname{PG}(\tau,\sigma)
		=\cesaro{H(A_t^{\mathrm{in}}\mid M^t)}_t
		-h(\bm A^{\mathrm{in}}).
		\label{eq:cvg-pg-mean}
	\end{equation}
\end{corollary}

\begin{proof}
	Summing \eqref{eq:pg_derivation} and using the entropy chain rule,
	\begin{equation}
		\frac1n\sum_{t=0}^{n-1}\operatorname{PG}_t
		=\frac1n\sum_{t=0}^{n-1}H(A_t^{\mathrm{in}}\mid M^t)
		-\frac{H(A_{0:n}^{\mathrm{in}})}n.
	\end{equation}
	Both terms on the right converge by
	Corollary~\ref{cor:cvg-work-and-rates} and
	Lemma~\ref{lem:cvg-finite-source}. Their limits give
	\eqref{eq:cvg-pg-mean}.
\end{proof} 

\subsection{Modularity-dissipation convergence}

\begin{proposition}[Mean modularity dissipation and work value]
  \label{prop:cvg-md}
  For any finite source--transducer pair $(\sigma,\tau)$,
  the Ces\`aro mean of $\operatorname{MD}_t$ defined in
  \eqref{eq:cvg-md-limit} exists and satisfies
  \begin{equation}
    \operatorname{MD}(\tau,\sigma)
    =h(\bm A^{\mathrm{out}})-h(\bm A^{\mathrm{in}})
    -w(\tau,\sigma).
    \label{eq:cvg-md-mean}
  \end{equation}
\end{proposition}

\begin{proof}
\emph{A finite-horizon rewrite.}
We rewrite $\sum_{t=0}^{n-1}\operatorname{MD}_t^{(N)}$
in terms of block entropies, work values, and bounded boundary terms.

Fix $N\ge1$ and $t<N$. With $X,Y,Z$ as in
\eqref{eq:md-registers}, the entropy identity
\eqref{eq:md-entropy-difference} and the work-value definition
\eqref{eq:wt} give
\begin{align}
  \operatorname{MD}_t^{(N)}
  &=H(X)-H(Y)+H(YZ)-H(XZ)\nonumber\\
  &=-w_t+H(YZ)-H(XZ).
\end{align}
Writing out the registers gives
\begin{align}
  w_t+\operatorname{MD}_t^{(N)}
  &=H(M^{t+1}A_{0:t+1}^{\mathrm{out}}A_{t+1:N}^{\mathrm{in}})-H(M^tA_{0:t}^{\mathrm{out}}A_{t:N}^{\mathrm{in}}).
\end{align}
For successive terms in the sum on the right-hand side, the positive entropy at step $t$
is the negative entropy at step $t+1$.
Summing over $t$ therefore leaves only the two endpoint terms, that is, for $N\ge n\ge1$,
\begin{align}
  \sum_{t=0}^{n-1}(w_t+\operatorname{MD}_t^{(N)})
  &=H(M^nA_{0:n}^{\mathrm{out}}A_{n:N}^{\mathrm{in}})
    -H(M^0A_{0:N}^{\mathrm{in}}).
  \label{eq:cvg-md-telescope}
\end{align}
Write $P=A_{0:n}^{\mathrm{in}}$,
$Q=M^nA_{0:n}^{\mathrm{out}}$, and $F=A_{n:N}^{\mathrm{in}}$.
Preparing the initial transducer memory $M^0$ independently, applying
the first $n$ transducer maps to $M^0P$, and retaining $Q$ defines
a channel $\mathcal C_n:P\to Q$. It acts trivially on $F$, so
$\rho_{QF}=(\mathcal C_n\otimes\operatorname{id}_F)(\rho_{PF})$
and the marginal state of $F$ is unchanged.

As in the proof of Corollary~\ref{cor:stinespring_independence}, independent
initialization gives
$\rho_{M^0PF}=\rho_{M^0}\otimes\rho_{PF}$.
Thus the right-hand side of \eqref{eq:cvg-md-telescope} becomes
\begin{align}
  H(QF)-H(M^0PF)
  &=H(QF)-H(PF)-H(M^0)
  \nonumber\\
  &=H(Q)-H(P)-H(M^0)+I(P;F)-I(Q;F),
\end{align}
where the second equality uses
$H(UF)=H(U)+H(F)-I(U;F)$ for $U=P$  and $U=Q$.
Finally, the entropy chain rule gives
$H(Q)=H(A_{0:n}^{\mathrm{out}})+H(M^n\mid A_{0:n}^{\mathrm{out}})$,
so
\begin{align}
  H(QF)-H(M^0PF)
  &=H(A_{0:n}^{\mathrm{out}})-H(A_{0:n}^{\mathrm{in}})
+H(M^n\mid A_{0:n}^{\mathrm{out}})-H(M^0)+I(P;F)-I(Q;F).
  \label{eq:cvg-md-endpoints}
\end{align}
Data processing \eqref{eq:cvg-dpi} for $\mathcal C_n$ gives
$I(Q;F)\le I(P;F)$. Together with $I(Q;F)\ge0$ and the
source cut bound \eqref{eq:cvg-source-cut}, this yields
\begin{equation}
  0\le I(P;F)-I(Q;F)
  \le I(P;F)\le2\ln d_B.
  \label{eq:cvg-md-future-bound}
\end{equation}
The memory term is bounded by
\eqref{eq:cvg-conditional-bounds} and \eqref{eq:cvg-entropy-bounds}:
\begin{equation}
  \left|H(M^n\mid A_{0:n}^{\mathrm{out}})-H(M^0)\right|
  \le2\ln d_M.
  \label{eq:cvg-md-memory-bound}
\end{equation}
Both bounds are independent of $n$ and $N$.

Combining these identities gives, for every $N\ge n\ge1$,
\begin{align}
	\sum_{t=0}^{n-1}\operatorname{MD}_t^{(N)}
	&=H(A_{0:n}^{\mathrm{out}})-H(A_{0:n}^{\mathrm{in}})
	-\sum_{t=0}^{n-1}w_t
	\nonumber\\
	&\quad+H(M^n\mid A_{0:n}^{\mathrm{out}})-H(M^0)
+I(P;F)-I(Q;F),
\end{align}
where the second line has combined absolute value at most
$2\ln d_M+2\ln d_B$, independently of $n$ and $N$.

\emph{The time average.}
The preceding rewrite expresses the accumulated modularity
dissipation in terms of block entropies and work values,
with an error bounded by $2\ln d_M+2\ln d_B$ uniformly in $N$.
For fixed $n$, each of the finitely many terms
$\operatorname{MD}_t^{(N)}$ converges to $\operatorname{MD}_t$
by \eqref{eq:cvg-md-limit}, while the block entropies and
work values are independent of $N$.
Taking $N\to\infty$ therefore gives the same error bound
with $\operatorname{MD}_t$ in place of
$\operatorname{MD}_t^{(N)}$.
Dividing by $n$ yields
\begin{align}
	\left|
	\frac1n\sum_{t=0}^{n-1}\operatorname{MD}_t
	-\left[
	\frac{H(A_{0:n}^{\mathrm{out}})-H(A_{0:n}^{\mathrm{in}})}n
	-\frac1n\sum_{t=0}^{n-1}w_t
	\right]\right|
	\le\frac{2\ln d_M+2\ln d_B}{n}.
	\label{eq:cvg-md-mean-error}
\end{align}
The bracket converges to
$h(\bm A^{\mathrm{out}})-h(\bm A^{\mathrm{in}})-w(\tau,\sigma)$
by Corollary~\ref{cor:cvg-work-and-rates},
while the right-hand side tends to zero.
Thus the Ces\`aro mean of $\operatorname{MD}_t$ exists and
satisfies \eqref{eq:cvg-md-mean}.
\end{proof}

\subsection{Entropy Rate Bounds for Sources with Classical Memory}
This appendix establishes tight upper and lower bounds for the entropy rate of a source with classical memory. We use this to bound the deficit of CQ transducers compared to optimal work extraction according to \cref{eq:qq-supremum-main}.
\label{apx:ER_bounds}
\begin{proposition}
    \label{prop:ER_bounds}
        Let $\rho_{\bm{A}^\mathrm{in}}$ be a finite stationary CQ source with entropy rate $h(\rho_{\bm{A}^\mathrm{in}})$, meaning that $B^t$ is classical and has a stationary probability distribution.
        Then
        \begin{equation}
         H(A^{\mathrm{in}}_t|A^{\mathrm{in}}_{0:t}B^0)_\rho\leq h(\rho_{\bm{A}^\mathrm{in}})\leq H(A^{\mathrm{in}}_{t}|A^{\mathrm{in}}_{0:t})_\rho,
         \label{eq:ER_bounds}
        \end{equation}
        and the two conditional entropies converge to the entropy rate:
        \begin{equation}
            \lim_{t\to\infty} H(A^{\mathrm{in}}_t|A^{\mathrm{in}}_{0:t}B^0)_\rho= h(\rho_{\bm{A}^\mathrm{in}})=\lim_{t\to\infty} H(A^{\mathrm{in}}_{t}|A^{\mathrm{in}}_{0:t})_\rho.
        \end{equation}
    \end{proposition}
    \begin{proof}
    Following \cite{cover2005elements}, a proof for the lower bound $ H(A^\mathrm{in}_n|A^\mathrm{in}_{1:n}B^{1})_\rho\leq h(\rho_{\bm{A}^\mathrm{in}})$ can be generalized to hold in this setting, under the assumption of the classical process being stationary. Here, $\rho_{A^\mathrm{in}_{1:n}B^{1}}$ denotes the joint state of quantum outputs at steps $1, 2,\dots ,n-1$ together with the classical latent state $B^{1}$, i. e.,
    \begin{equation}
        \rho_{A^\mathrm{in}_{1:n}B^{1}}=\sum_{b^1\in B^{1}}p(b^1)\ket{b^1}\bra{b^1}\otimes \rho_{A^\mathrm{in}_{1:n}}^{b^{1}},
    \end{equation}
    where $ \rho_{A^\mathrm{in}_{1:n}}^{b^{1}}$ describes the full quantum state of outputs at steps $1$ through to $n-1$, given the classical latent state at $1$ is $b^1$.
    Stationarity of the latent states implies stationarity of outputs, thus $\rho_{A^\mathrm{in}_{1:t}}=\rho_{A^\mathrm{in}_{1+k:t+k}}$ for all $k\in\mathbb{Z}$.
    The states $\ket{b^1}\bra{b^1}$ are orthonormal states on a sufficiently high-dimensional quantum system. Taking an additional latent state from the past into account, we get
    \begin{equation}
        \rho_{A^\mathrm{in}_{1:n}B^{1}B^{0}}=\sum_{b^1,b^0\in B^1B^0}p(b^1,b^0)\ket{b^1}\bra{b^1}\otimes\ket{b^0}\bra{b^0}\otimes \rho_{A^\mathrm{in}_{1:n}}^{b^{1}},
    \end{equation}
    such that $ \text{tr}_{B^0}(\rho_{A^\mathrm{in}_{1:n}B^{1}B^{0}})=\rho_{A^\mathrm{in}_{1:n}B^{1}}$.
    Using this, we show that
    \begin{equation}
        H(A^\mathrm{in}_n|A^\mathrm{in}_{1:n}B^1)_\rho= H(A^\mathrm{in}_n|A^\mathrm{in}_{1:n}B^{-k:2})_\rho.
        \label{eq:past_extension}
    \end{equation}
    With $S(\rho)$ as the von Neumann entropy of the density operator $\rho$, we use the direct-sum property of quantum entropy, as given in \cite[p.~325]{khatri2020principles}, to write
    \begin{align}
        H(A^\mathrm{in}_n|A^\mathrm{in}_{1:n}B^1)_\rho&=H(A^\mathrm{in}_{1:n+1}B^1)_\rho-H(A^\mathrm{in}_{1:n}B^1)_\rho\\
        &=H(B^1)+\sum_{b^1\in B^1}p(b^1)S(\rho^{b^1}_{A^\mathrm{in}_{1:n+1}})-H(B^1)-\sum_{b^1\in B^1}p(b^1)S(\rho^{b^1}_{A^\mathrm{in}_{1:n}})\\
        &=\sum_{b^1\in B^1}p(b^1)\bigl[S(\rho^{b^1}_{A^\mathrm{in}_{1:n+1}})-S(\rho^{b^1}_{A^\mathrm{in}_{1:n}})\bigr]
    \end{align}
    and
    \begin{align}
    \label{eq:direct_sum_latent}
        H(A^\mathrm{in}_n|A^\mathrm{in}_{1:n}B^1B^0)_\rho&=\sum_{b^1,b^0\in B^1B^0}p(b^1,b^0)\bigl[S(\rho^{b^1}_{A^\mathrm{in}_{1:n+1}})-S(\rho^{b^1}_{A^\mathrm{in}_{1:n}})\bigr]\\
        &=\sum_{b^1\in B^1}p(b^1)\bigl[S(\rho^{b^1}_{A^\mathrm{in}_{1:n+1}})-S(\rho^{b^1}_{A^\mathrm{in}_{1:n}})\bigr].
    \end{align}
    This follows from the structure of the classical latent states, irrespective of whether the emitted systems are classical or quantum.
    Iteratively adding additional preceding latent states does not change this equality, leading to \cref{eq:past_extension}.
    Next, we will show that
    \begin{equation}
     H(A^\mathrm{in}_n|A^\mathrm{in}_{1:n}B^{-k:2})_\rho= H(A^\mathrm{in}_n|A^\mathrm{in}_{-k:n}B^{-k:2})_\rho.
        \label{eq:2nd_past_extension}
    \end{equation}
    Recalling \cref{eq:direct_sum_latent}, we can write
    \begin{equation}
    \label{eq:state:structure}
        \rho^{b^1b^0}_{A^\mathrm{in}_{0:n}}= \rho^{b^1}_{A^\mathrm{in}_{1:n}}\otimes\sum_{x}T_x^{b^1,b^0}\rho^{(x)}_{A^\mathrm{in}_0}= \rho^{b^1}_{A^\mathrm{in}_{1:n}}\otimes\rho_{A^\mathrm{in}_0}^{b^1b^0},
    \end{equation}
    where $T_x^{b^1,b^0}$ is the conditional probability of emission label $x$ given the latent state transition $b^0\to b^1$. 
    For a fixed $b^1$, $\rho_{A^\mathrm{in}_0}^{b^1b^0}$ can be written as a product state with $\rho^{b^1}_{A^\mathrm{in}_{1:n}}$ because any correlation between the systems is mediated by $b^1$.
    Accordingly, $S(\rho^{b^1b^0}_{A^\mathrm{in}_{0:n}})=S( \rho^{b^1}_{A^\mathrm{in}_{1:n}})+S(\rho_{A^\mathrm{in}_0}^{b^1b^0})$, and
    \begin{align}
    \label{eq:direct_sum_percept}
        H(A^\mathrm{in}_n|A^\mathrm{in}_{0:n}B^1B^0)_\rho&=\sum_{b^1,b^0\in B^1B^0}p(b^1,b^0)\bigl[S(\rho^{b^1b^0}_{A^\mathrm{in}_{0:n+1}})-S(\rho^{b^1b^0}_{A^\mathrm{in}_{0:n}})\bigr]\\
        &=\sum_{b^1\in B^1}p(b^1)\bigl[S(\rho^{b^1}_{A^\mathrm{in}_{1:n+1}})-S(\rho^{b^1}_{A^\mathrm{in}_{1:n}})\bigr]+\sum_{b^1,b^0\in B^1B^0}p(b^1,b^0)\underbrace{\bigl[S(\rho^{b^1b^0}_{A^\mathrm{in}_{0}})-S(\rho^{b^1b^0}_{A^\mathrm{in}_{0}})\bigr]}_{=0}\\
        &=H(A^\mathrm{in}_n|A^\mathrm{in}_{1:n}B^1)_\rho.
    \end{align}
    Once again, this also holds when including arbitrarily many states $B^k$ from the past, because of the structure of the source state from \cref{eq:state:structure}.
    We then get
    \begin{equation}
        H(A^\mathrm{in}_n|A^\mathrm{in}_{-k:n}B^{-k:2})_\rho\leq  H(A^\mathrm{in}_n|A^\mathrm{in}_{-k:n})_\rho
    \end{equation}
    since conditioning can only reduce entropy, and
    \begin{equation}
         H(A^\mathrm{in}_n|A^\mathrm{in}_{-k:n})_\rho= H(A^\mathrm{in}_{n+k+1}|A^\mathrm{in}_{1:n+k+1})_\rho
    \end{equation}
    by stationarity of the underlying classical dynamics \cite{cover2005elements}.
    In particular, 
    \begin{equation}
        H(A^\mathrm{in}_{n}|A^\mathrm{in}_{1:n}B^1)_\rho\leq \lim_{k\to\infty}H(A^\mathrm{in}_{n+k+1}|A^\mathrm{in}_{1:n+k+1})_\rho
        \label{eq:lower_bound}
    \end{equation}
    also holds, given the limit exists.
    \par
    With the entropy rate given by
    \begin{equation}
         h(\bm{A}^\mathrm{in})=\lim_{n\to\infty}\frac{H(A^\mathrm{in}_{1:n})_\rho}{n-1}=\lim\limits_{n\to\infty}\frac{1}{n-1}\sum\limits_{i=1}^{n-1}H(A^\mathrm{in}_{i}|A^\mathrm{in}_{1:i})_\rho,
         \label{eq:entropy_rate}
    \end{equation}
    we can also use the stationarity of $\rho_{A^\mathrm{in}_{1:n}}$ \cite{huang2023engines} to show that
    \begin{equation}
    H(A^\mathrm{in}_{n}|A^\mathrm{in}_{1:n})_\rho\geq h(\rho_{\bm{A}^\mathrm{in}}),
    \label{eq:upper_bound}
    \end{equation}
    as
    \begin{equation}
        \lim_{n\to\infty}H(A^\mathrm{in}_{n}|A^\mathrm{in}_{1:n})_\rho=h(\rho_{\bm{A}^\mathrm{in}}),
        \label{eq:upper_bound2}
    \end{equation}
    due to the terms of the series on the right hand side of \cref{eq:entropy_rate} taking on the same value in the limit \cite{cover2005elements}.
    Existence of the limit in \cref{eq:upper_bound2} follows from the
    sequence $H(A_n^{\mathrm{in}}\mid A_{1:n}^{\mathrm{in}})_\rho$
    being non-increasing by strong
    subadditivity, and nonnegative by separability of
    the emitted systems.
    Combining equations (\ref{eq:lower_bound}), (\ref{eq:upper_bound}) and (\ref{eq:upper_bound2}) leads to bounds for the entropy rate
    \begin{equation}
         H(A^\mathrm{in}_n|A^\mathrm{in}_{1:n}B ^1)_\rho\leq h(\rho_{\bm{A}^\mathrm{in}})\leq H(A^\mathrm{in}_{n}|A^\mathrm{in}_{1:n})_\rho
         \label{eq:ER_bounds_proof}
    \end{equation}
    that are equivalent to the fully classical case.
    
    Next, we will show that the bounds \cref{eq:ER_bounds_proof} converge to the same value as $n$ goes to infinity.
    The proof given in \cite{cover2005elements} for the tightness of the bounds can be extended to our setting by noticing that quantum conditional mutual information is nonnegative \cite[p.~326,~Theorem~7.6]{khatri2020principles}:
    \begin{equation}
        H(A^\mathrm{in}_{n}|A^\mathrm{in}_{1:n})_\rho-H(A^\mathrm{in}_n|A^\mathrm{in}_{1:n}B^1)_\rho=I[B^1;A^\mathrm{in}_n|A^\mathrm{in}_{1:n}]_\rho.
    \end{equation}
    Further
    \begin{equation}
        H(B^1)\geq\lim_{n\to\infty}I[B^1;A^\mathrm{in}_{1:n}]_\rho,
    \end{equation}
    as $B^1$ is a classical system \cite[p.~336,~Prop.~7.12]{khatri2020principles}.
    Then, by the chain rule, we have
    \begin{equation}
        H(B^1)\geq\sum_{i=1}^\infty I[B^1;A^\mathrm{in}_i|A^\mathrm{in}_{1:i}]_\rho.
    \end{equation}
    From this and from the non-negativity of quantum conditional mutual information, it follows that
    \begin{equation}
        \lim_{n\to\infty}I[B^1;A^\mathrm{in}_n|A^\mathrm{in}_{1:n}]_\rho=0.
    \end{equation}
    Thus, the bounds for the entropy rate given in \cref{eq:ER_bounds} are also tight for this hybrid classical–quantum source.
    \end{proof}

\section{Work-value balance for arbitrary transducers}
\label{app:general-work-balance}

To quantify the thermodynamic value of prediction,
we decompose the mean work value
(\cref{eq:mean_work_value}) into a \emph{process value}
minus a \emph{transducer cost}.
In the general setting, this cost is the time average
of the \emph{quantum modularity dissipation} defined in Appendix~\ref{app:md-identities}.

\begin{proposition}[Process value and transducer cost]
\label{prop:general-work-balance}
	For any finite source $\sigma$ and finite transducer $\tau$
	with independently initialized memories,
	\begin{align}
		w(\tau,\sigma)
		=h(\bm A^{\mathrm{out}})-h(\bm A^{\mathrm{in}})
		-\operatorname{MD}(\tau,\sigma).
		\label{eq:process-work-balance}
	\end{align}
\end{proposition}

\begin{proof}
Proposition~\ref{prop:cvg-md} directly gives
\eqref{eq:process-work-balance}.
\end{proof}

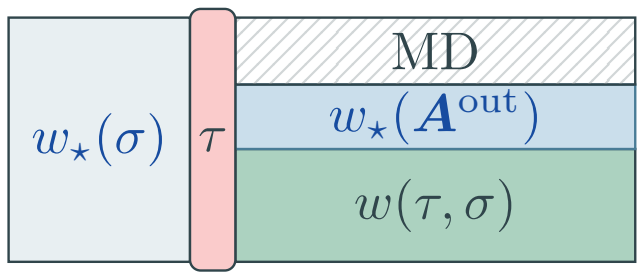
\begin{figure}[t]
  \centering
  \begingroup%
\providecolor{revisionblue}{HTML}{174CA0}%
\definecolor{balanceInk}{HTML}{30454B}%
\definecolor{balanceInput}{HTML}{E8EFF2}%
\definecolor{balanceOutput}{HTML}{CADEEB}%
\definecolor{balanceBlue}{HTML}{497C96}%
\definecolor{balanceWork}{HTML}{ACD2C0}%
\definecolor{balanceLocal}{HTML}{DCEEE4}%
\definecolor{balancePredict}{HTML}{90C5B0}%
\definecolor{balanceGate}{HTML}{FACBCB}%
\begin{tikzpicture}[x=1cm,y=.82cm,draw=balanceInk,text=balanceInk,
  font=\normalsize,line width=.45pt,every node/.style={inner sep=0pt},
  balance loss/.style={pattern=north east lines,pattern color=balanceInk!22}]
  \newcommand{\balanceBar}[5]{%
    \path[draw=balanceInk,#1] (#2,#4) rectangle (#3,#5);}
  \newcommand{\balanceTransducer}{%
    \path[draw=balanceInk,fill=balanceInput] (0,-.80) rectangle (1.20,1.17);
    \node[text=revisionblue] at (.60,.185) {$w_{\star}(\sigma)$};
    \path[draw=balanceInk,fill=balanceGate,rounded corners=2pt]
      (1.20,-.87) rectangle (1.50,1.24);
    \node at (1.35,.185) {$\tau$};}
  \balanceBar{fill=balanceWork}{1.50}{4.145}{-.80}{.11}
  \path[draw=balanceBlue,fill=balanceOutput] (1.50,.11) rectangle (4.145,.63);
  \balanceBar{balance loss}{1.50}{4.145}{.63}{1.17}
  \balanceTransducer
  \node at (2.8225,-.345) {$w(\tau,\sigma)$};
  \node[text=revisionblue] at (2.8225,.37) {$w_{\star}(\bm A^{\mathrm{out}})$};
  \node at (2.8225,.90) {$\operatorname{MD}$};
\end{tikzpicture}%
\endgroup%
\caption{How transducers transform work value.
The source's optimal
quantum work value $w_{\star}(\sigma)$ splits into the mean work value 
accessible with a given transducer, $w(\tau,\sigma)$ (green), work value
	remaining in the output stream $w_\star(\bm A^{\mathrm{out}})=\ln d_A-h(\bm A^{\mathrm{out}})$
	(blue), and quantum modularity dissipation
	$\operatorname{MD}$ (hatched) [\cref{eq:process-work-balance}]. The illustration assumes $w(\tau,\sigma)\geq0$.}
  \label{fig:general-work-balance}
\end{figure}

The process value in \cref{eq:process-work-balance} is the entropy-rate
difference $h(\bm A^{\mathrm{out}})-h(\bm A^{\mathrm{in}})$ and thus
depends only on the input and output processes. It gives a common
work-value bound for all source--transducer pairs realizing these
processes. The nonnegative transducer cost
$\operatorname{MD}(\tau,\sigma)$ additionally depends on the
transducer's internal memory organization and quantifies the
reduction from this bound due to discarded correlations~\cite{grimsmo2013quantum,boyd2018thermodynamics,loomis2020thermodynamically} (see also \Cref{fig:general-work-balance}).

In particular, thermalizing $\tau$ has
$h(\bm A^{\mathrm{out}})=\ln d_A$, so comparing
\cref{eq:process-work-balance} with \cref{eq:predictive-work-balance} gives
$\operatorname{MD}(\tau,\sigma)=\operatorname{PG}(\tau,\sigma)$.

\section{Proof of Theorem~\ref{thm:predictive-work}}
\label{apx:proof_thm1}

\begin{proof}
\emph{Work bounds and gap identities.}
Starting from the work value in \eqref{eq:wt}, we obtain
\begin{align}
  w_t
  &=H(M^{t+1}A_t^{\mathrm{out}})-H(M^tA_t^{\mathrm{in}})
  \nonumber\\
  &=H(A_t^{\mathrm{out}}\mid M^{t+1})
    -H(A_t^{\mathrm{in}}\mid M^t)
    +H(M^{t+1})-H(M^t)
  \nonumber\\
  &=\ln d_A-H(A_t^{\mathrm{in}}\mid M^t)
    +H(M^{t+1})-H(M^t).
\end{align}
The second equality is the entropy chain rule. The last uses that the transducers are thermalizing,
which gives $H(A_t^{\mathrm{out}}\mid~M^{t+1})=\ln d_A$.
Averaging over the first $n$ steps, the sum of memory-entropy differences telescopes, giving
\begin{equation}
  \frac1n\sum_{t=0}^{n-1}w_t
  =\ln d_A-\frac1n\sum_{t=0}^{n-1}
    H(A_t^{\mathrm{in}}\mid M^t)
    +\frac{H(M^n)-H(M^0)}n.
\end{equation}
By \eqref{eq:cvg-entropy-bounds}, the last term has absolute
value at most $\ln d_M/n$ and therefore tends to zero as $n\to\infty$.
The two means exist by Corollary~\ref{cor:cvg-work-and-rates},
so taking $n\to\infty$ gives
\begin{equation}
  w(\tau,\sigma)
  =\ln d_A-\cesaro{H(A_t^{\mathrm{in}}\mid M^t)}_t.
  \label{eq:cvg-work-conditional}
\end{equation}
For any memoryless transducer, \eqref{eq:wt} gives
$w_t=H(A_t^{\mathrm{out}})-H(A_t^{\mathrm{in}})\leq\ln d_A-H(A_t^{\mathrm{in}})$,
with equality at every step for a memoryless thermalizing transducer, so taking
the time average yields the optimum in \eqref{eq:memoryless-optimum}.
Corollary~\ref{cor:cvg-pg}, specifically \eqref{eq:cvg-pg-mean},
identifies the conditional-entropy mean as
$h(\bm A^{\mathrm{in}})+\operatorname{PG}(\tau,\sigma)$.
Substitution yields
\begin{equation}
  w(\tau,\sigma)
  =\ln d_A-h(\bm A^{\mathrm{in}})
    -\operatorname{PG}(\tau,\sigma),
\end{equation}
which gives the second equality in \eqref{eq:predictive-work-balance} once \eqref{eq:qq-supremum-main} is established below.
Expanding $H(A_t^{\mathrm{in}}\mid M^t)=H(A_t^{\mathrm{in}})-I(A_t^{\mathrm{in}};M^t)$ in \eqref{eq:cvg-work-conditional} gives the first equality in \eqref{eq:predictive-work-balance}. Nonnegativity of mutual information and conditional mutual information then gives the lower and upper bounds in \Cref{thm:predictive-work}.

\emph{Equations~\eqref{eq:qq-supremum-main} and \eqref{eq:finite-window-work-bound}.}
For any finite transducer, nonnegativity of conditional mutual
information gives $\operatorname{MD}(\tau,\sigma)\ge0$.
Moreover, $H(A_{0:n}^{\mathrm{out}})\le n\ln d_A$ implies
$h(\bm A^{\mathrm{out}})\le\ln d_A$.
Thus \eqref{eq:process-work-balance} gives
\begin{equation}
  w(\tau,\sigma)
  \le h(\bm A^{\mathrm{out}})-h(\bm A^{\mathrm{in}})
  \le\ln d_A-h(\bm A^{\mathrm{in}}). \label{eq:work_inequality_theorem_1}
\end{equation}

To approach this bound, fix $L\ge1$ and let $\tau_L$ have a memory
of $L$ input-sized registers, initially in $\pi_A^{\otimes L}$.
At each step, the map discards the contents of cell $L$,
transfers the contents of cells $1,\ldots,L-1$ to cells
$2,\ldots,L$, respectively, and stores the current input
in cell $1$.
It emits an independent $\pi_A$.
This defines a fixed quantum channel with memory dimension $d_A^L$.
Thus,
\begin{equation}
  H(A_t^{\mathrm{in}}\mid M^t)
  =H(A_t^{\mathrm{in}}\mid
    A_{\max(0,t-L):t}^{\mathrm{in}}).
\end{equation}
Since $\tau_L$ is thermalizing, \eqref{eq:cvg-work-conditional}
and the definition of $c_L$ in \eqref{eq:cvg-window-mean} give
$w(\tau_L,\sigma)=\ln d_A-c_L$.
The bound in Lemma~\ref{lem:cvg-finite-source} therefore yields
\begin{equation}
  0\le\ln d_A-h(\bm A^{\mathrm{in}})-w(\tau_L,\sigma)
  \le\frac{2\ln d_B}{L+1}.
  \label{eq:cvg-learning-approximation}
\end{equation}
Taking $L\to\infty$ together with \cref{eq:work_inequality_theorem_1} proves \eqref{eq:qq-supremum-main}.
\end{proof}

\section{Work value}
\label{apx:work_value}

This appendix specifies the thermodynamic assumptions and derives
the two operational interpretations of the work value shown in
Fig.~\ref{fig:operational-protocols}. 
\subsection{Learning followed by a final work-extraction step}
\label{apx:learn_extract}
This section derives the operational interpretation in
Fig.~\ref{fig:operational-protocols}(a) from the work-extraction
protocol of Skrzypczyk, Short, and Popescu (SSP)~\cite{skrzypczyk2014work}.
This section also identifies learning dynamics that require no work investment.

\subsubsection{The SSP protocol}

We assume finite-dimensional memory, input, and output systems with the same fully degenerate Hamiltonians before and after each
transducer step, a thermal reservoir at temperature $T$, and the ideal weight used in the SSP protocol. The fresh reservoir systems
and the weight are initially mutually uncorrelated and independent of the source and transducer. Following Ref.~\cite{skrzypczyk2014work},
we assume unitary dynamics that conserve energy on average and commute with translations of the weight. Work denotes the weight's
mean energy increase, in units of $k_{\mathrm B}T$, and is required to be independent of its initial state.

Within the SSP protocol, the state transformation $\rho_X\mapsto\rho'_X$ can be executed in two stages, using the
thermal state $\pi_X=I_X/d_X$ as the intermediate state.
To reach $\pi_X$, the SSP protocol couples $X$ successively
to fresh thermal bath qubits and the weight. With sufficiently many
such interactions, the expected work extracted in the first stage
can be made arbitrarily close to $\ln d_X-H(X)_\rho$
\cite{skrzypczyk2014work}.

For a full-rank target state $\rho'_X$, a reversed version of the first-stage protocol prepares $\rho'_X$ from $\pi_X$ at a work
cost approaching $\ln d_X-H(X)_{\rho'}$. For a rank-deficient target, an arbitrarily close full-rank state is prepared, with the
same limiting work cost by continuity of entropy. Combining the two stages therefore yields net expected work arbitrarily close
to the free-energy bound $H(X)_{\rho'}-H(X)_\rho$ \cite[p.~4]{skrzypczyk2014work}.

\subsubsection{The final work-extraction step}
After $t$ learning steps, we use the SSP protocol to evaluate the
work value of a prescribed transformation of $M^t A_t^{\mathrm{in}}$.

\emph{Work value for a prescribed state transformation}---After $t$ learning steps, apply the SSP protocol to
the input $\rho_{M^tA_t^{\mathrm{in}}}$, transforming it into the output state
$\rho'_{M^{t+1}A_t^{\mathrm{out}}}
=\Theta(\rho_{M^tA_t^{\mathrm{in}}})$. The input's joint density operator $\rho_{M^tA_t^{\mathrm{in}}}$
is assumed known from the source and transducer models,
allowing the SSP protocol to be tailored to it.
The expected extracted work therefore approaches the work
value defined in \cref{eq:wt},
\begin{equation}
 H(M^{t+1}A_t^{\mathrm{out}})_{\rho'}
 -H(M^tA_t^{\mathrm{in}})_\rho
 =w_t(\tau,\sigma).
 \label{eq:ssp-prescribed-output}
\end{equation}
Producing the prescribed output marginal this way can destroy
correlations with the source memory that $\Theta$ would preserve.
However, such correlations need not be reproduced because this extraction
step concludes the experiment.

At each extraction time $t$, the SSP protocol can bring the expected
work within any prescribed $\varepsilon>0$ of $w_t(\tau,\sigma)$
by using sufficiently many thermal bath qubits~\cite{skrzypczyk2014work}.
Since $\varepsilon$ is arbitrary and the time average of
$w_t(\tau,\sigma)$ equals $w(\tau,\sigma)$ by
Corollary~\ref{cor:cvg-work-and-rates}, the expected work averaged
over separate learn--extract experiments can be made arbitrarily
close to $w(\tau,\sigma)$.

\emph{Work value under joint thermalization and the work value of predictive information}---If the final state is freely chosen, the expected extracted work
is maximized by fully thermalizing both the learned memory and
the next input. To isolate the work made available by the next
input, we subtract the work extractable from the memory alone:
\begin{equation}
 \bigl[\ln(d_Md_A)-H(M^tA_t^{\mathrm{in}})\bigr]
 -\bigl[\ln d_M-H(M^t)\bigr]
 =\ln d_A-H(A_t^{\mathrm{in}}\mid M^t).
\end{equation}
For a thermalizing transducer, the time average of this quantity
equals $w(\tau,\sigma)$ by \eqref{eq:cvg-work-conditional}. 
Here, the average is taken over final extraction steps.

Of this work, $\ln d_A-H(A_t^{\mathrm{in}})$ is available from
the input alone. Subtracting it leaves $\mathrm{PI}_t=I(A_t^{\mathrm{in}};M^t)$,
the gain from extracting jointly from memory and input rather than
separately. This gives the operational interpretation of predictive
information in the first equality in \cref{eq:predictive-work-balance}.

\subsubsection{Learning}
Both learning strategies below admit a work-free implementation
using a unitary $U$ on the memory and input followed by thermal
replacement of the carrier. The resulting transition map is
\begin{equation}
 \Theta(X_{MA})
 =\operatorname{Tr}_A[U X_{MA}U^\dagger]\otimes\pi_A,
 \label{eq:work_free_learner}
\end{equation}
where $U$ is unitary. To implement this map, apply $U$ to the memory and input, then swap $A$ with a fresh
thermal reservoir system of the same type. The swap transfers
the post-unitary state of $A$ to the reservoir,
leaving the memory marginal unchanged and the emitted carrier
in the independent thermal state $\pi_A$.
For degenerate Hamiltonians, both operations conserve energy and
can act trivially on the SSP weight. This implementation of
\eqref{eq:work_free_learner} therefore neither invests nor extracts
work and requires only a fresh thermal ancilla.

Including the source memory $B^{t+1}$, the implementation realizes
$\Theta\otimes\operatorname{id}_{B^{t+1}}$ with $\Theta$ given by
\eqref{eq:work_free_learner}. Thus, the updated transducer memory has the correlations
with the source memory prescribed by $\Theta$.\newline

\emph{Work-free learning for perturbed-coin sources}---The one-bit BMI update admits a work-free implementation of the form \eqref{eq:work_free_learner}. To this end, we construct a unitary of the form required by \cref{eq:work_free_learner}. 
Let $\rho_{MAR}$ be the joint state immediately before a learning
step, with $R$ comprising the source memory and any other untouched
systems. Since the transducer memory $M$ is classical, this state
has the general form
$\rho_{MAR}=\sum_m\ket{m}\bra{m}_M\otimes\omega^m_{AR}$,
where each $\omega^m_{AR}$ is positive and its trace is the
probability of memory value $m$.

It is useful to expand the $A$ part of each block in the Helstrom
basis selected by $m$,
\begin{equation}
 \omega^m_{AR}
 =\sum_{y,z=0}^1
   \ket{\Pi_y^m}\bra{\Pi_z^m}_A
   \otimes\langle\Pi_y^m|\omega^m_{AR}|\Pi_z^m\rangle,
\end{equation}
where, for each memory value $m$, $\{\ket{\Pi_y^m}\}_{y=0,1}$ denotes
the orthonormal basis defining the  Helstrom measurement specified by BMI.
The matrix elements are operators on $R$. On the basis state
$\ket{m}_M\ket{\Pi_y^m}_A$, the BMI update should write $y$ into
memory. To implement the BMI update by a unitary on $MA$, its action on the
basis states must be reversible. We therefore store $m\oplus y$ in the carrier $A$ (before it is
thermalized), so that $m$ can be recovered from the two output
labels of $U$. Here, $\oplus$ denotes addition modulo two. This gives
\begin{equation}
 U:\ket{m}_M\ket{\Pi_y^m}_A
 \longmapsto \ket{y}_M\ket{m\oplus y}_A,
 \qquad m,y\in\{0,1\}.
\end{equation}
This map takes one
orthonormal basis to another and is therefore unitary.
Applying $U$ to the memory and input gives
\begin{align}
 (U\otimes I_R)\rho_{MAR}(U^\dagger\otimes I_R)=\sum_{m,y,z=0}^1
   \ket{y}\bra{z}_M
   \otimes\ket{m\oplus y}\bra{m\oplus z}_A
   \otimes\langle\Pi_y^m|\omega^m_{AR}|\Pi_z^m\rangle.
\end{align}
Since \eqref{eq:work_free_learner} replaces the carrier $A$ by an
independent thermal state after $U$, the joint state of the updated
memory and $R$ is obtained by tracing out $A$. Using
$\langle m\oplus z|m\oplus y\rangle=\delta_{yz}$, we obtain
\begin{align}
 \operatorname{Tr}_A\!\left[
   (U\otimes I_R)\rho_{MAR}(U^\dagger\otimes I_R)\right]
=\sum_{m,y=0}^1
   \ket{y}\bra{y}_M
   \otimes\langle\Pi_y^m|\omega^m_{AR}|\Pi_y^m\rangle.
 \label{eq:bmi-zero-work-update}
\end{align}
Swapping the outgoing carrier $A$ with a thermal qubit appends an
independent $\pi_A$. This is precisely the BMI measurement and
memory update, including its correlations with $R$. 
Thus the one-bit rule attaining the asymptotic CQ work value in
Theorem~\ref{thm:optimal_strategy} admits learning without work investment,
followed by the final extraction step above.\newline

\emph{Work-free learning for arbitrary finite sources}---We use the
$L$-register transducers $\tau_L$ that approach the optimal quantum
work value $w_\star(\sigma)$ as in \cref{eq:qq-supremum-main}. At each learning
step, a cyclic permutation stores the new input in register $1$,
shifts the contents of registers $1,\ldots,L-1$ to $2,\ldots,L$,
and transfers the content of register $L$ to the outgoing carrier.
Swapping that carrier with a fresh thermal system realizes
\eqref{eq:work_free_learner} while preserving the stored inputs'
correlations with future inputs.
By \eqref{eq:cvg-learning-approximation},
\begin{equation}
 0\le\ln d_A-h(\bm A^{\mathrm{in}})-w(\tau_L,\sigma)
 \le\frac{2\ln d_B}{L+1}.
\end{equation}
Consequently, arbitrarily large finite memory suffices to approach
the optimal quantum work value using zero-work learning.

\subsection{Parallel sequential work extraction}
\label{apx:average_bound}
In this section, we provide an operational interpretation of our work value using a resource-theoretic framework for thermodynamic
implementations of quantum processes~\cite{faist2018fundamental} and apply it
to the parallel source--transducer protocol in Fig.~\ref{fig:operational-protocols}(b).
Let $\Gamma_S=\exp[-\hat H_S/(k_{\mathrm B}T)]$ denote the unnormalized Gibbs
operator for a system $S$ with Hamiltonian $\hat H_S$. 
An information battery $W$ is a system consisting of a fixed number of qubits with fully degenerate Hamiltonians.
Work is stored or retrieved by changing the number
of pure qubits, with the remaining qubits maximally
mixed.
A global implementation
$\Lambda_{XW\to YW}$ of the logical operation $\mathcal E_{X\to Y}$ is
required in this framework to be Gibbs-sub-preserving,
\begin{equation}
  \Lambda_{XW\to YW}(\Gamma_X\otimes\Gamma_W)
  \leq\Gamma_Y\otimes\Gamma_W .
  \label{eq:admissible_condition}
\end{equation}
Let $w$ denote the change in stored work, measured in units of $k_{\mathrm B}T$,
so that $w>0$ corresponds to work deposited in the information battery and $w<0$
to work supplied by it. For a prescribed change $w$ in the information battery, the reduced implementation map must fulfill~\cite[Proposition~I]{faist2018fundamental}
\begin{equation}
  \mathcal T_{X\to Y}(\Gamma_X)\leq \mathrm e^{-w}\Gamma_Y .
  \label{eq:admissible_condition_reduced}
\end{equation}
To specify the implementation of $\mathcal E_{X\to Y}$
on the fixed input state $\rho_X$, while accounting for correlations of \(X\) with other systems, we consider a purification
$\rho_{XR}$ on a reference system $R$.  We require the implementation
map to reproduce the prescribed process
with error at most $\varepsilon$ in purified distance,
\begin{equation}
  P\!\left((\mathcal T_{X\to Y}\otimes\operatorname{id}_R)(\rho_{XR}),
           (\mathcal E_{X\to Y}\otimes\operatorname{id}_R)(\rho_{XR})\right)
  \leq\varepsilon .
  \label{eq:purified_distance_channel_implementation}
\end{equation}
Here $P(\omega,\zeta)=\sqrt{1-\|\sqrt{\omega}\sqrt{\zeta}\|_1^2}$
for a normalized operator $\zeta$. Since every extension of
$\rho_X$ is obtained by a channel on $R$, contractivity of the purified
distance gives the same bound for the actual input correlations~\cite{tomamichel2016quantum}. 
For any $w$ in \cref{eq:admissible_condition_reduced}, the implementation can be extended to a trace-preserving, Gibbs-preserving channel without
increasing the purified-distance error
\cite[Proposition 2 and Corollary 3(c)]{faist2018fundamental}. This makes \cref{eq:purified_distance_channel_implementation} a bound on the realized output state of our implementation.
The largest admissible change in stored work,
\begin{equation}
  \hat w^{(\varepsilon)}_{\Gamma_X,\Gamma_Y}(\mathcal E_{X\to Y},\rho_X)
  \coloneqq \max_{\mathcal T_{X\to Y},\,w}\;w ,
  \label{eq:coherent_relative_entropy}
\end{equation}
is the coherent relative entropy in natural logarithm units~\cite[Eq.~(2)]{faist2018fundamental}. The optimization
is over completely positive, trace-nonincreasing implementation maps and work
values satisfying \cref{eq:admissible_condition_reduced,eq:purified_distance_channel_implementation}.
The one-shot quantity in \cref{eq:coherent_relative_entropy} has a simple form
in the i.i.d.\ limit. For $N$ independent copies of $\mathcal E_{X\to Y}$ on
the fixed input state $\rho^{\otimes N}_X$, the asymptotic equipartition property gives,  provided the
error sequence $\varepsilon_N$ satisfies the conditions
specified in~\cite[Proposition~39]{faist2018fundamental},
\begin{equation}
  \lim_{N\to\infty}\frac1N
  \hat w^{(\varepsilon_N)}_{\Gamma_X^{\otimes N},\Gamma_Y^{\otimes N}}
     (\mathcal E_{X\to Y}^{\otimes N},\rho_X^{\otimes N})
  =D(\rho_X\Vert\Gamma_X)-D(\rho_Y\Vert\Gamma_Y),
  \label{eq:asymptotic-work-value}
\end{equation}
where $\rho_Y=\mathcal E_{X\to Y}(\rho_X)$ and the relative entropies are
evaluated in nats.

Consider $N$ initially independent source--transducer
pairs. 
At each step $t$, identify $X=M^t A_t^{\mathrm{in}}$,
$Y=M^{t+1} A_t^{\mathrm{out}}$, and
$\mathcal E_{X\to Y}=\Theta$.
The degenerate Hamiltonians in the source-transducer setting give $\Gamma_X=I_X$ and $\Gamma_Y=I_Y$.
Equation~(\ref{eq:asymptotic-work-value}) then gives
\begin{align}
    \lim_{N\to\infty}\frac{1}{N}
    \widehat w^{(\varepsilon_N)}_{I_X^{\otimes N},
    I_Y^{\otimes N}}(\Theta^{\otimes N},\rho_X^{\otimes N})
    &= H(Y)_{\rho'}-H(X)_\rho \notag\\
    &= w_t(\tau,\sigma).
    \label{eq:aep-work-value}
\end{align}
At each step $t$, we employ a fresh information
battery $W_{t,N}$ for the collective implementation
on the $N$ source--transducer pairs. Its initial
and target states $\beta_{t,N}$ and $\beta'_{t,N}$ when implementing $\Theta^{\otimes N}$ on $\rho_X^{\otimes N}$
contain $\lambda_1$ and $\lambda_2$ maximally mixed
qubits, respectively, with all remaining qubits pure.
By \cite[Proposition 4(ii)]{faist2018fundamental},
the entropy reduction $(\lambda_1-\lambda_2)\ln 2$
can approach the coherent relative entropy from below
up to a rounding error of at most $\ln 2$.
Equation~(\ref{eq:aep-work-value}) therefore gives the intended work gain
\begin{equation}
    v_{t,N} := H(\beta_{t,N})-H(\beta'_{t,N})
    = Nw_t(\tau,\sigma)+o(N).
    \label{eq:asymptotic_VTN}
\end{equation}
Since the difference of $\lambda_1$ and $\lambda_2$ is $O(N)$,
an information battery with $O(N)$
qubits suffices~\cite[proof~of~Proposition~4]{faist2018fundamental}.

In a continuing experiment, approximation errors from
previous steps may introduce correlations between the source--transducer pairs. We therefore apply the implementations designed
for the ideal input states and bound the deviations
from the ideal dynamics.
Let $\omega_{t,N}$ and $\widetilde\omega_{t,N}$ denote
the ideal and actual joint states of the source and transducer memories and all batteries used before step $t$.
Denote the corresponding ideal and physical evolution
maps by $\mathcal E_{t,N}$ and $\Lambda_{t,N}$,
including the source evolution and the initialization
of a fresh battery at each step.
The implementation guarantee on the ideal input reads
\begin{equation}
    P\bigl(
        \Lambda_{t,N}(\omega_{t,N}),
        \mathcal E_{t,N}(\omega_{t,N})
    \bigr)\leq\varepsilon_N.
\end{equation}
Defining $d_{t,N}:=
P(\widetilde\omega_{t,N},\omega_{t,N})$,
the triangle inequality and contractivity of the
purified distance give
\begin{align}
    d_{t+1,N}
    &=
    P\bigl(
        \Lambda_{t,N}(\widetilde\omega_{t,N}),
        \mathcal E_{t,N}(\omega_{t,N})
    \bigr) \notag\\
    &\leq
    \underbrace{P\bigl(
        \Lambda_{t,N}(\widetilde\omega_{t,N}),
        \Lambda_{t,N}(\omega_{t,N})
    \bigr)}_{\leq d_{t,N}} \notag\\
    &\quad+
    \underbrace{P\bigl(
        \Lambda_{t,N}(\omega_{t,N}),
        \mathcal E_{t,N}(\omega_{t,N})
    \bigr)}_{\leq\varepsilon_N} \notag\\
    &\leq d_{t,N}+\varepsilon_N.
\end{align}
Since $d_{0,N}=0$, iteration gives
\begin{equation}
    d_{t,N}\leq t\varepsilon_N.
    \label{eq:parallel-accumulated-error}
\end{equation}

For a fixed number $K$ of steps, let
$\widetilde\beta'_{0:K,N}$ denote the actual joint final
state of the $K$ batteries and
$\beta'_{0:K,N}:=\bigotimes_{t=0}^{K-1}\beta'_{t,N}$
their ideal joint final state.
By contractivity under partial trace and \cref{eq:parallel-accumulated-error} at $t=K$,
\begin{equation}
    P(\widetilde\beta'_{0:K,N},\beta'_{0:K,N})
    \leq d_{K,N} \leq K\varepsilon_N.
\end{equation}

The realized joint free-energy gain is
\begin{equation}
    W_{K,N} :=
    \sum_{t=0}^{K-1} H(\beta_{t,N})
    - H(\widetilde{\beta}'_{0:K,N}).
\end{equation}
By additivity of entropy on the ideal product state
$\beta'_{0:K,N}$, the difference between actual and
intended work is given by
\begin{align}
    W_{K,N} - \sum_{t=0}^{K-1} v_{t,N}
    &= \sum_{t=0}^{K-1} H(\beta'_{t,N})
    - H(\widetilde{\beta}'_{0:K,N}) \\
    &= H(\beta'_{0:K,N})
    - H(\widetilde{\beta}'_{0:K,N}).
\end{align}
Since the trace distance is bounded by the purified
distance \cite[Lemma~3.17]{tomamichel2016quantum}, we have
\begin{equation}
    \delta_{K,N} :=
    \frac{1}{2}
    \|\widetilde{\beta}'_{0:K,N}-\beta'_{0:K,N}\|_1
    \leq K\varepsilon_N.
\end{equation}
The Fannes--Audenaert inequality
\cite{audenaert2007sharp} therefore gives
\begin{align}
    \left|H(\beta'_{0:K,N})
    - H(\widetilde{\beta}'_{0:K,N})\right|
    &\leq \delta_{K,N}\ln(d^W_{K,N}-1)
    + h_2(\delta_{K,N}) \\
    &\leq K\varepsilon_N\ln d^W_{K,N}+\ln 2,
\end{align}
where $d^W_{K,N}\coloneqq\prod_{t=0}^{K-1}d_{W_{t,N}}$ is the total dimension of the battery registers used across all $K$ time steps for the $N$ parallel source--transducer pairs
and we have used the bound $h_2(x)\leq\ln 2$
on the binary entropy.
Thus,
\begin{equation}
    \frac{1}{KN}
    \left|W_{K,N}-\sum_{t=0}^{K-1}v_{t,N}\right|
    \leq
    \frac{K\varepsilon_N\ln d^W_{K,N}+\ln 2}{KN}
    \xrightarrow[N\to\infty]{}0,
\end{equation}
where convergence follows from
$\ln d^W_{K,N}=O(KN)$ and $\varepsilon_N\to0$
at fixed $K$.
Using the asymptotic expression for $v_{t,N}$ in
\cref{eq:asymptotic_VTN}, this leads to
\begin{align}
    \lim_{N\to\infty}\frac{W_{K,N}}{KN}
    &= \frac{1}{K}\sum_{t=0}^{K-1}
    \lim_{N\to\infty}\frac{v_{t,N}}{N}\\
    &= \frac{1}{K}\sum_{t=0}^{K-1}w_t(\tau,\sigma),
\end{align}
with $w_t(\tau,\sigma)$ as defined in \cref{eq:wt}.

Using the convergence established in Appendix~\ref{app:entropy-rate-convergence},
we get
\begin{equation}
    \lim_{K\to\infty}\lim_{N\to\infty}
    \frac{W_{K,N}}{KN}=w(\tau,\sigma).
\end{equation}
Thus, the mean work value is approached by sequential thermodynamic implementations of $\Theta^{\otimes N}$,
with the number of parallel pairs tending to infinity
before the time-average limit is taken.

The Gibbs-preserving channels considered above
constitute a more general class of free operations
than thermal operations, which couple the processed
systems and battery to a thermal reservoir through
energy-conserving unitaries.
For fully degenerate Hamiltonians, the same
asymptotic work value can be attained by implementing
$\Theta$ through a local unitary Stinespring dilation
on each of the $N$ copies, followed by conditional erasure of the complementary systems $E^{\otimes N}_t$, using $(M^{t+1}A_t^{\mathrm{out}})^{\otimes N}$ as quantum
side information \cite{faist2015minimal, rio2011thermodynamic, faist2021thermodynamic}.
This resets the ancillary systems for reuse, as
depicted in Fig.~\ref{fig:operational-protocols}(b).

\subsection{Sequential protocols with classical memory.}
\label{apx:gu_strategy}
Huang et al. consider CQ sources generated by classical hidden
Markov models with quantum outputs
\cite{huang2023engines,huang2026time}.
Their sequential protocols update a Bayesian prior using observed
work values, whose distribution depends on the spectral
decomposition of the state to which extraction is tailored.
Work outcomes thus supply the information used for the memory
update. This provides another operational setting for extracting
work at every step, in which the choice of extraction protocol
also determines the information available for future decisions.
The memory-update costs are discussed in
Ref.~\cite[Sec.~5.2]{huang2023engines} and
Ref.~\cite[Appendix~J]{huang2026time}.

\section{The Bayesian Maximum Information Strategy}
\label{apx:bmi}
Throughout this appendix, all probabilities and input
states are implicitly conditioned on the current
memory value. 
Let $a_t^{\mathrm{in}}$ denote a measurement outcome
of nonzero probability and $\Pi_{a_t^{\mathrm{in}}}$
its corresponding POVM element.
To describe the BMI strategy, we first express the next input state conditioned on the current measurement outcome as
 \begin{align}
    \label{eq:state_update}
           \rho_{A^\mathrm{in}_{t+1}|a^\mathrm{in}_{t}} &=\left((1-q)r^{a^\mathrm{in}_{t}}_0+qr^{a^\mathrm{in}_{t}}_1\right)\rho^{(0)}+
           \left((1-q)r^{a^\mathrm{in}_{t}}_1+qr^{a^\mathrm{in}_{t}}_0\right)\rho^{(1)},
    \end{align}
    where, given a prior distribution $p_{B^{t+1}}$ encoded in $M^{t}$,
    \begin{equation}
    \label{eq:general_posteriors}
        r^{a^\mathrm{in}_{t}}_i=\frac{\text{tr}(\Pi_{a^\mathrm{in}_{t}}\rho^{(i)})p_{B^{t+1}}(i)}{\text{tr}(\Pi_{a^\mathrm{in}_{t}}\rho_{A^\mathrm{in}_{t}})}
    \end{equation}
    describes the posterior probability $p_{B^{t+1}\mid a^\mathrm{in}_{t}}(i)$ that the latent state is $B^{t+1}=i$, given the measurement outcome $a^\mathrm{in}_{t}$.
    Thus, \cref{eq:state_update} corresponds to a Bayesian update followed by the action of the perturbed-coin source on the posterior distribution.
    The resulting probability $p_{B^{t+2}\mid a^\mathrm{in}_{t}}(0)=(1-q)r^{a^\mathrm{in}_{t}}_0+qr^{a^\mathrm{in}_{t}}_1$ serves as a prior for the next round of Bayesian updating.
    The BMI strategy consists of using the maximum information (MI) measurement \cite{levitin1995optimal} to encode the updated prior $p_{B^{t+2}\mid a^\mathrm{in}_{t}}(0)=(1-q)r^{a^\mathrm{in}_{t}}_0+qr^{a^\mathrm{in}_{t}}_1$ in memory, which gives an expected input state in the next step according to \cref{eq:state_update}.

\section{Proof of Theorem \ref{thm:optimal_strategy}}
\label{apx:thm2}
\begin{figure}[htb]
    \centering
    \begin{tikzpicture}[scale=1]
        \draw[help lines, color=T-Q-L0, dashed] (0,0) grid (9.9,5.9);
        \draw[->,ultra thick] (0,0)--(10,0) node[right]{$\Pi$};
        \draw[->,ultra thick] (0,0)--(0,6);

        \draw[T-Q-V1, thick] plot [smooth] coordinates {(0,3.5)  (1,4)  (2.5,2.3)  (3,3)   (4.3,2.5)                                     (4.8,2)};
         \draw[T-Q-V1, thick] plot [smooth] coordinates {(5.4,2) (6,3.5)  (7,2.3)  (8,3.1)  (10,2.5) } node[right]{$x^*(\Pi)$};

        \draw[T-Q-V4, thick] plot [smooth] coordinates {(0,4)  (1,4.1)  (2.5,3)  (3,5)   (4,3.5)                                    (4.5,2.8) (4.8,2.3)};
        \draw[T-Q-V4, thick] plot [smooth] coordinates {(5.4,2.3) (6,4.2)  (7,2.7)  (8,4)  (10,5.1) }node[right]{$x^*_q(\Pi)$};

         \draw[T-Q-V1, thick, looseness=0.5]  (4.8,2) to[out=-45,in=180] (5.1,1.7) to[out=0,in=245] (5.4,2);

          \draw[T-Q-V4, thick, looseness=0.5] (4.8,2.3) to[out=-45,in=180] (5.1,1.7) to[out=0,in=245] (5.4,2.3);

        \draw[dashed, thick] (5.1,0) to (5.1,6) node[above]{Helstrom measurement};
    \end{tikzpicture}
    \caption{Schematic illustration of the objective functions used in the proof of \Cref{thm:optimal_strategy}. The POVM $\Pi$ parametrizes the admissible measurement choices. 
    With $H(B^{t+1}|M^{t+1})$ as an increasing function of $x^*$ and $H(A^\mathrm{in}_{t+1}|M^{t+1})$ as an increasing function of $x^*_q$ it is possible to show that $x^*\leq x^*_q$. 
    At the same time, $x^*$ is minimal at the MI measurement, which coincides with the Helstrom measurement within the restrictions present in the problem statement.  
    For this special point $x^*=x^*_q$ holds, establishing one-step optimality.}
    \label{fig:proof_idea}
\end{figure}
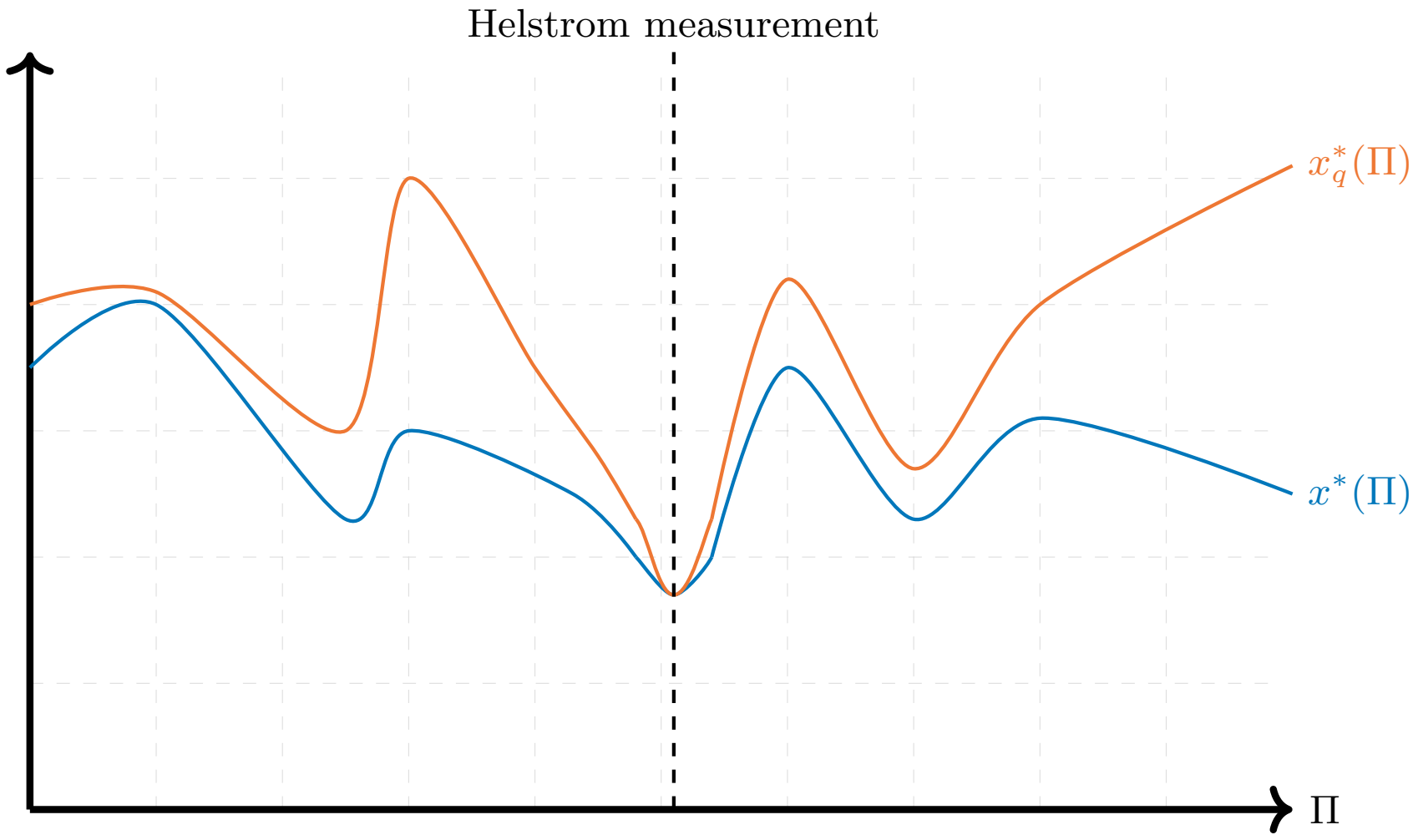

The main idea of the proof, illustrated in Figure \ref{fig:proof_idea}, is to view $H(B^{t+1}|M^{t+1})$ and $H(A^\mathrm{in}_{t+1}|M^{t+1})_\rho$ as functions of the POVM at step $t$.
We show that the known minimizer of  $H(B^{t+1}|M^{t+1})$ also minimizes $H(A^\mathrm{in}_{t+1}|M^{t+1})_\rho$. 
This is achieved by using various properties of the binary entropy function, the Helstrom and MI measurements, and the form of $\rho_{A^\mathrm{in}_{t+1}}$ under the assumption of a perturbed-coin source.
 We start by defining the function $P:[0,1/4]\to[0,\log2]$ by
 \begin{equation}
 \label{eq:define_p}
     P(x)\coloneqq H\left(\frac{1+\sqrt{1-4x}}{2}\right),
 \end{equation}
 with 
 \begin{equation}
 \label{eq:binary_entropy}
      H(y)\coloneqq-y\log y-(1-y)\log(1-y)
 \end{equation}
    as the binary entropy function, and proving some lemmas related to it. The function $P(x)$ is increasing because the binary entropy from \cref{eq:binary_entropy} is decreasing on $[1/2,1]$. 
 We will use $P'(x)$ and $P''(x)$ as shorthand for the first and second derivatives. 
  We consider a source with two classical latent states and switching probability \(q\). 
    The relevant parameter for the two pure qubit output states is their overlap $\mathrm{tr}(\rho^{(0)}\rho^{(1)})=\cos^2\theta$. 
    Then, for each POVM element as part of a measurement,  we get posterior probabilities $r_i$ for $B^{t+1}=0$ with corresponding measurement probabilities $\lambda_i$ and $\sum_i\lambda_i=1$.
    We investigate the properties of this measurement more closely in the following, which leads to a study of the asymptotic behavior of the BMI strategy. 
    The von Neumann entropy in terms of a prior distribution $u$ over the output states is given by 
    \begin{equation}
        H(u\rho^{(0)}+(1-u)\rho^{(1)})=H\left(\frac{1}{2}\left(1-\sqrt{1-4(1-\cos^2\theta)u(1-u)}\right)\right),
        \label{eq:convenient_work_extraction}
    \end{equation}
    where $\left(1-\sqrt{1-4(1-\cos^2\theta)u(1-u)}\right)/2$ is an eigenvalue of $u\rho^{(0)}+(1-u)\rho^{(1)}$ and $H(\cdot)$ denotes the binary entropy as defined in \cref{eq:binary_entropy}.
    For $r_0$ as a posterior for the classical latent state at $t$ we have $u=(1-2q)r_0+q$, and 
    \begin{equation}
    u(1-u)=q(1-q)+(1-2q)^2r_0(1-r_0), 
    \label{eq:recursion}
    \end{equation}
    which is an affine transformation of $r_0(1-r_0).$
    We also define $\bar{r}_i=r_i(1-r_i)$ and 
    \begin{equation}
    \label{eq:Qdef}
    Q(x)\coloneqq P((1-\cos^2\theta)(q(1-q)+(1-2q)^2x)).
    \end{equation}
    Then $Q(\bar{r}_i)=S\left(\left((1-2q)r_i+q\right)\rho^{(0)}+\left(1-\left(\left(1-2q\right)r_i+q\right)\right)\rho^{(1)}\right)$, which is the von Neumann entropy of $\rho_{A^\mathrm{in}_{t+1}}$ given the distribution $r_i$ over $B^{t+1}$. The function $Q(x)$ is nondecreasing because $P(x)$ is increasing and the affine transformation of $x$ in \cref{eq:Qdef} is also increasing. 
    Crucially, we also have 
    \begin{equation}
        P(\bar{r}_i)=H(r_i)
    \end{equation}
    after some algebra. 
    We then connect our understanding of the Helstrom measurement, the BMI strategy's asymptotic behavior, and resulting entropy expressions to give a proof of~\Cref{thm:optimal_strategy}.
    
 To start the proof, we give a monotonicity criterion by Biernacki and Krzyż \cite[Lemma~1]{law1955monotonity}, as stated in \cite[Lemma~1]{baricz2014landen}:
 \begin{lemma}
 \label{lem:biernacki}
     Consider the power series $f(x)=\sum_{n=0}^\infty A_nx^n$ and $g(x)=\sum_{n=0}^\infty B_nx^n$, where $A_n\in\mathbb{R}$ and $B_n>0$ for all $n\in\{0,1,\dots\}$, and suppose that both converge on $(-r,r)$, $r>0$. If the sequence $\{A_n/B_n\}_{n\geq0}$ is increasing (decreasing), then the function $x\to f(x)/g(x)$ is increasing (decreasing) too on $(0,r)$.
 \end{lemma}
 A proof of \Cref{lem:biernacki} can be found in \cite[Lemma~1]{law1955monotonity}.
\begin{lemma}
    \label{lem:curvature}
    For any $x\in[0,1/4]$ 
    \begin{equation}
    \label{eq:lem_curvature}
      \frac{P''(x)}{P'(x)}=\begin{cases}
            -\infty,&\mathrm{for}\ x=0\\
          -\frac{1}{2x\sqrt{1-4x}\,\mathrm{arctanh}(\sqrt{1-4x})}+\frac{2}{(1-4x)},&\mathrm{for}\ x\in(0,1/4)\\
          -\frac{4}{3},&\mathrm{for}\ x=1/4
          \end{cases}
    \end{equation}
    and $P''(x)/P'(x)$ is negative and increasing.
\end{lemma}

    \begin{proof}
        Equation (\ref{eq:lem_curvature}) for $x\in(0,1/4)$ is obtained through some straightforward algebra and by using
        \begin{equation}
            \mathrm{artanh} x=\frac{1}{2}\log\frac{1+x}{1-x}.
        \end{equation}
        We will consider the behavior of \cref{eq:lem_curvature} at $x=1/4$ after substituting
        \begin{equation}
        \label{eq:lem_vartrafo}
            t=\sqrt{1-4x},
        \end{equation}
        when we can write
          \begin{equation}
            \label{eq:lem_curvaturet}
            \frac{P''(x)}{P'(x)}=-\frac{2}{t(1-t^2)\,\mathrm{arctanh}(t)}+\frac{2}{t^2}=2\frac{\mathrm{artanh}(t)-\frac{t}{1-t^2}}{ t^2\mathrm{artanh}(t)}.
            \end{equation}
        We then use the series representations
        \begin{align}
        \label{eq:lem_series}
            \mathrm{artanh}(t)=\sum_{k=0}^\infty \frac{1}{2k+1}t^{2k+1},
            \qquad
            \frac{t}{1-t^2}=\sum_{k=0}^\infty t^{2k+1},
        \end{align}
        where the second equation can be obtained by modifying the geometric series.
        To continue, we express \cref{eq:lem_curvaturet} fully in terms of power series:
        \begin{equation}
        \label{eq:lem_powah_quotient}
             \frac{P''(x)}{P'(x)}=2\frac{\mathrm{artanh}(t)-\frac{t}{1-t^2}}{ t^2\mathrm{artanh}(t)}=2\frac{\sum_{k=0}^\infty \left(\frac{1}{2k+1}t^{2k+1}-t^{2k+1}\right)}{t^2\sum_{k=0}^\infty \frac{1}{2k+1}t^{2k+1}}=-2\frac{\sum_{k=0}^\infty \frac{2k+2}{2k+3}t^{2k}}{\sum_{k=0}^\infty \frac{1}{2k+1}t^{2k}}.
        \end{equation}
         By plugging $t=0$ into \cref{eq:lem_powah_quotient}, we get
        \begin{equation}
          \frac{P''(x=1/4)}{P'(x=1/4)}=-2\frac{\frac{2}{3}}{1}=-\frac{4}{3}.
        \end{equation}
        To see that \cref{eq:lem_curvature} diverges for $x=0$, notice that
        \begin{equation}
           \lim_{t\to1^-} t\left(1-t^2\right)\mathrm{arctanh}(t)= \lim_{t\to1^-}\left(t-t^3\right)\sum_{k=0}^\infty \frac{1}{2k+1}t^{2k+1}= \lim_{t\to1^-} \sum_{k=0}^\infty \frac{1}{2k+1}\left(t^{2k+2}-t^{2k+4}\right)=0.
        \end{equation}
        This gives a divergence in \cref{eq:lem_curvaturet}, and in turn, we have that \cref{eq:lem_curvature} holds. The interchange of the limit and summation is justified
by uniform convergence, since the tail of the series
starting at $k=K$ is bounded by $1/(2K+1)$ independently
of $t\in(0,1)$.
        \par
        By the monotonicity criterion of Biernacki and Krzyż (see \Cref{lem:biernacki})
        \cite[Lemma 1]{law1955monotonity}, the quotient of power series appearing in
        \cref{eq:lem_powah_quotient} is decreasing (due to the minus sign) provided that the sequence
        $A_k/B_k$ is increasing, where
        \begin{equation}
            A_k=\frac{2k+2}{2k+3},
            \qquad
            B_k=\frac{1}{2k+1}.
        \end{equation}
        We have
        \begin{equation}
           \frac{A_{k+1}}{B_{k+1}}- \frac{A_{k}}{B_{k}}=\frac{(2k+4)(2k+3)}{2k+5}-\frac{(2k+2)(2k+1)}{2k+3}=\frac{8k^2+32k+26}{(2k+3)(2k+5)}\geq0
        \end{equation}
        by some straightforward algebra, which means the sequence $A_k/B_k$ is increasing for $k\geq0$.
        Due to the nature of the transformation of variables in \cref{eq:lem_vartrafo} we have that \cref{eq:lem_curvature} is increasing.
        Since we also have $P''(x=1/4)/P'(x=1/4)=-4/3$ and $x\leq1/4$, \cref{eq:lem_curvature} is also negative, finishing the proof.
\end{proof}
\begin{lemma}
    \label{lem:increasing_trafo}
    For any $x\in(0,1/4]$, $\theta\in(0,\pi)$ and $q\in[0,1]$,
    \begin{equation}
    \label{eq:lem_increasing_trafo}
         \frac{P''(x)}{P'(x)}\leq\frac{P''((1-\cos^2\theta)(q(1-q)+(1-2q)^2x))}{P'((1-\cos^2\theta)(q(1-q)+(1-2q)^2x))}(1-\cos^2\theta)(1-2q)^2
    \end{equation}
    holds.
\end{lemma}
\begin{proof}
        For $q=1/2$, we have
        \begin{equation}
             \frac{P''(x)}{P'(x)}\leq0
        \end{equation}
        holding true through \Cref{lem:curvature}.
        For $q\ne1/2$, we start by investigating part of the function of $x$ within the argument:
        \begin{align}
            x&\leq\frac{1}{4}\\
            \Rightarrow (1-1+4q-4q^2)x&\leq q-q^2\\ 
             \Rightarrow x&\leq q(1-q)+(1-2q)^2x.
        \end{align}
        With lemma \ref{lem:curvature} it follows that
        \begin{equation}
        \label{eq:lem_classpartial}
             \frac{P''(x)}{P'(x)}\leq\frac{P''(q(1-q)+(1-2q)^2x)}{P'(q(1-q)+(1-2q)^2x)}
        \end{equation}
        and in turn 
        \begin{equation}
         \label{eq:lem_increasing_trafonotheta}
         \frac{P''(x)}{P'(x)}\leq\frac{P''(q(1-q)+(1-2q)^2x)}{P'(q(1-q)+(1-2q)^2x)}(1-2q)^2
    \end{equation}
        holds because $(1-2q)^2\leq1$ and the right-hand side of \cref{eq:lem_classpartial} is negative.
        \par
        In order to prove the statement for any angle $\theta$, we notice that $c\coloneqq(1-\cos^2\theta)$ is a number between zero and one and then build on \cref{eq:lem_increasing_trafonotheta} by multiplying $\Tilde{x}\coloneqq q(1-q)+(1-2q)^2x$ by $c$ and then showing
        \begin{equation}
        \label{eq:c_fraction}
           \frac{P''(\Tilde{x})}{P'(\Tilde{x})}(1-2q)^2\leq  \frac{P''(c\Tilde{x})}{P'(c\Tilde{x})}c(1-2q)^2
        \end{equation}
        for any $c\in(0;1]$ and $\Tilde{x}$ as a constant.
        We set $d=c\Tilde{x}$. 
        Since $x>0$ and $\theta\in(0,\pi)$, both $\tilde{x}$
        and $d=c\tilde  {x}$ are strictly positive.
        At $x=1/4$, both sides are well-defined by \Cref{lem:curvature}.
        After multiplying \cref{eq:c_fraction} by $\Tilde{x}/(1-2q)^2$ for $\Tilde{x}\ne0$, it then becomes
         \begin{equation}
         \label{eq:d_fraction}
              \frac{P''(\Tilde{x})}{P'(\Tilde{x})}\Tilde{x}\leq\frac{P''(d)}{P'(d)}d.
        \end{equation}
        Showing that the right-hand side of \cref{eq:d_fraction} is decreasing in $d$ is then sufficient to prove the lemma, because $d\leq \Tilde{x}$.
        We use the substitution
        \begin{equation}
            t=\sqrt{1-4d},
        \end{equation}
        allowing us to write
        \begin{equation}
        \label{eq:lem_power_series2}
             \frac{P''(d)}{P'(d)}d=-\frac{\sum_{k=0}^\infty \frac{2k+2}{2k+3}t^{2k}}{2\sum_{k=0}^\infty \frac{1}{2k+1}t^{2k}}(1-t^2)=-\frac{\sum_{k=0}^\infty \frac{2k+2}{2k+3}t^{2k}-\sum_{k=0}^\infty \frac{2k+2}{2k+3}t^{2k+2}}{2\sum_{k=0}^\infty \frac{1}{2k+1}t^{2k}}=-\frac{\sum_{k=0}^\infty \frac{1}{(2k+3)(2k+1)}t^{2k}}{\sum_{k=0}^\infty \frac{1}{2k+1}t^{2k}},
        \end{equation}
        due to the same series representation as in the proof of lemma \ref{lem:curvature} and an index shift in the numerator to express it in one series. 
        By the monotonicity criterion of Biernacki and Krzyż
        \cite[Lemma 1]{law1955monotonity} as stated in \Cref{lem:biernacki}, the quotient of power series appearing in
        \cref{eq:lem_power_series2} is increasing (due to the minus sign) provided that the sequence
        $A_k/B_k$ is decreasing, where
        \begin{equation}
            A_k=\frac{1}{(2k+3)(2k+1)},\ B_k=\frac{1}{2k+1}.
        \end{equation}
        It is clear that $A_k/B_k=1/(2k+3)$ is decreasing. 
        Transforming back to $d$, we have that the right-hand side of \cref{eq:d_fraction} is decreasing in $d$, which completes the proof.        
    \end{proof}
    \begin{lemma}
        \label{lem:symmetry of helstrom posteriors}
       Let $\sigma^{(0)}$ and $\sigma^{(1)}$ be arbitrary pure qubit states with $0<\cos^2\theta<1$ and with prior
    probabilities $p(\sigma^{(0)})=s$ and $p(\sigma^{(1)})=1-s$, with $0<s<1$. 
    With the Helstrom operator given by $\Lambda\coloneqq s\sigma^{(0)}-(1-s)\sigma^{(1)}$ \cite{helstrom1969quantum}, let $\Pi^+$ be the projector on the eigenspace of the positive eigenvalue of $\Lambda$. 
    The POVM elements $\{\Pi^+,\Pi^-\}$ therefore form the Helstrom measurement \cite{varga2024maximum, helstrom1969quantum}.
    Define the posterior probabilities
    \begin{equation}
    r_\pm
    =
    \frac{\mathrm{tr}(\sigma^{(0)}\Pi^\pm)p(\sigma^{(0)})}
    {\sum_{k=0}^1 \mathrm{tr}(\sigma^{(k)}\Pi^\pm)p(\sigma^{(k)})}.
    \label{eq:Bayesian_update}
    \end{equation}
    Then $r_+=1-r_-$.
    \end{lemma}
    \begin{proof}
        By unitary invariance, we may assume without loss of generality that $\sigma^{(0)}=\ket{0}\bra{0}$ and
        \begin{equation}
            \sigma^{(1)}=\begin{pmatrix}
                \cos^2\theta&\sin\theta\cos\theta\\
                \sin\theta\cos\theta&\sin^2\theta
            \end{pmatrix}.
        \end{equation}
        For these two states, we can now directly derive an equation for the projector $\Pi^+$ through the Helstrom operator
        \begin{equation}
             \Lambda=\begin{pmatrix}
                s-(1-s)\cos^2\theta& -(1-s)\sin\theta\cos\theta\\
                 -(1-s)\sin\theta\cos\theta& -(1-s)\sin^2\theta
            \end{pmatrix}.
        \end{equation}
        The state
        \begin{equation}
            \ket{\psi}=\cos{\phi}\ket{0}+\sin\phi\ket{1}
        \end{equation}
        is an eigenvector of $\Lambda$ if and only if $\bra{\psi}\Lambda\ket{\psi^\bot}=0$,
        with
        \begin{equation}
            \ket{\psi^\bot}=-\sin{\phi}\ket{0}+\cos{\phi}\ket{1}.
        \end{equation}
        This yields
        \begin{equation}
            \bra{\psi}\Lambda\ket{\psi^\bot}=-\frac{s}{2}\sin(2\phi)-\frac{1-s}{2}\sin(2(\theta-\phi))
        \end{equation}
        by direct calculation and in turn 
        \begin{equation}
        \label{eq:helstrom_angle}
            s\sin(2\phi_H)=(s-1)\sin(2(\theta-\phi_H))
        \end{equation}
        as a condition for the angle  $\phi_H$ of the projector corresponding to the Helstrom measurement.
        \par
        Plugging $\Pi^+=\ket{\psi}\bra{\psi}$ and $p(\sigma^{(0)})$ into \cref{eq:Bayesian_update} yields
        \begin{equation}
        \label{eq:lem_r0}
            r_+=\frac{s\cos^2\phi}{s\cos^2\phi+(1-s)\cos^2(\phi-\theta)}
        \end{equation}
        and
         \begin{equation}
         \label{eq:lem_r1}
            r_-=\frac{s\sin^2\phi}{s\sin^2\phi+(1-s)\sin^2(\phi-\theta)}
        \end{equation}
        after some algebra.
        From equations (\ref{eq:lem_r0}) and (\ref{eq:lem_r1}) we have
        \begin{equation}
            \frac{r_+}{1-r_+} \frac{r_-}{1-r_-}=\left(\frac{s}{1-s}\right)^2\frac{\cos^2\phi\sin^2\phi}{\cos^2(\phi-\theta)\sin^2(\phi-\theta)}=\left(\frac{s}{1-s}\right)^2\left(\frac{\sin(2\phi)}{\sin(2(\phi-\theta))}\right)^2
        \end{equation}
        after some algebra, where for $\phi=\phi_H$
        \begin{align}
             \frac{r_+}{1-r_+}&=\frac{1-r_-}{r_-}\\
             \Leftrightarrow r_{+}r_-&=(1-r_+)(1-r_-)\\
             \Leftrightarrow r_+&=1-r_-
        \end{align}
        follows from \cref{eq:helstrom_angle}.
    \end{proof}

    \begin{lemma}
    \label{lem:hel_majority}
     Let $\sigma^{(0)}$ and $\sigma^{(1)}$ be arbitrary pure qubit states with prior
    probabilities $p(\sigma^{(0)})=s$ and $p(\sigma^{(1)})=1-s$ and $\mathrm{tr}(\sigma^{(0)}\sigma^{(1)})=\cos^2\theta$. 
    Then, for any POVM with outcomes $\{a_i\}_{i\geq 0}$ and Bayesian posteriors $r_i$ according to \cref{eq:general_posteriors},
    \begin{equation}
        \sum_ip(a_i)H(r_i)\geq P\left(\cos^2\theta s(1-s)\right)=P\left(\cos^2\theta P^{-1}H(s)\right)
    \end{equation}
    holds.
    \end{lemma}
    \begin{proof}
    Given an expected state $\rho$, the success probability  for the Helstrom discrimination of two states reduces to
    \begin{equation}
    p_\mathrm{s}=\mathrm{tr}(\Pi^+\rho)r_++\mathrm{tr}(\Pi^-\rho)(1-r_-)=r_+
    \label{eq:rplus_p}
    \end{equation}
    as $\{\Pi^+,\Pi^-\}$ is a POVM and with $r_+=1-r_-$ from \Cref{lem:symmetry of helstrom posteriors}.
    It alternatively reduces to
    \begin{equation}
        p_\mathrm{s}=\frac{1}{2}\left(1+\sqrt{1-4s(1-s)\cos^2\theta}\right),
        \label{eq:r_form}
    \end{equation}
    in accordance with \cite{barnett2009quantum, helstrom1969quantum}. 
    The entropy bound follows from the symmetry of the Helstrom posteriors around $1/2$ together with the
information optimality of the Helstrom measurement for two pure states \cite{levitin1995optimal}.
    Some algebra leads to $P(s(1-s))=H(s)\Rightarrow s(1-s)=P^{-1}(H(s))$, proving the remaining equality together with \cref{eq:define_p}. 
    For deterministic priors, identical states, or orthogonal
states, the inequality follows directly, with equality
attainable by the Helstrom measurement.
    \end{proof}

 \begin{lemma}
    \label{lem:1_bit_sufficience}
        For the sequence of prior values $\{u_t\}_{t\geq0}$ encoded in the respective memory spaces $\{M^t\}_{t\geq0}$ of a transducer that implements the BMI strategy while extracting work from a perturbed-coin source with distinct outputs, there exist two prior values $p_0=u_F$ and $p_1=1-u_F$ such that for any $\epsilon>0$ there exists an $N\in\mathbb{N}$ with $\min\{|u_t-p_0|,|u_t-p_1|\}<\epsilon$ for all $t\geq N$.
        Those prior values are
         \begin{equation}
        \{p_0,p_1\}=\{\frac{1}{2}\pm\frac{1}{2}\sqrt{\frac{(1-2q)^2(1-\cos^2\theta)}{1-(1-2q)^2\cos^2\theta}}\}.
        \label{eq:fixed_point_ps0}
    \end{equation}
\end{lemma}
\begin{proof}
     Using \cref{eq:recursion,eq:rplus_p,eq:r_form}, we can write down the recursion
    \begin{equation}
        u_{t+1}(1-u_{t+1})=q(1-q)+(1-2q)^2\cos^2\theta\,u_t(1-u_t)
    \end{equation}
    for the prior probabilities $u_t$, where $|(1-2q)^2\cos^2\theta|<1$ due to $\cos^2\theta<1$. 
    Then, subtracting its fixed-point equation $u_F(1-u_F)=q(1-q)+(1-2q)^2\cos^2\theta u_F(1-u_F)$ gives
    \begin{equation}
        u_{t+1}(1-u_{t+1})-u_F(1-u_F)=(1-2q)^2\cos^2\theta \left(u_t(1-u_t)-u_F(1-u_F)\right),
    \end{equation}
    leading to 
    \begin{equation}
        u_t(1-u_t)=u_F(1-u_F)+((1-2q)^2\cos^2\theta)^t\left(u_0(1-u_0)-u_F(1-u_F)\right).
    \end{equation}
    The fixed point $f=u_F(1-u_F)$ can be explicitly calculated as 
    \begin{equation}
        f=\frac{q(1-q)}{1-(1-2q)^2\cos^2\theta},
    \end{equation}
    where we get $p_0=(1+\sqrt{1-4f})/2$ and $p_1=(1-\sqrt{1-4f})/2$.
    Through direct calculation, we thus get
    \begin{equation}
        \{p_0,p_1\}=\{\frac{1}{2}\pm\frac{1}{2}\sqrt{\frac{(1-2q)^2(1-\cos^2\theta)}{1-(1-2q)^2\cos^2\theta}}\}.
    \end{equation}
\end{proof}

\begin{lemma}
\label{lem:one_bit_convergence}
For $0<q<1$, $q\neq1/2$, and $0<\cos^2\theta<1$, a transducer implementing the BMI strategy, initialized at the fixed points discussed in \Cref{lem:1_bit_sufficience}, reaches a stationary joint distribution with the source’s latent state and achieves the corresponding asymptotic work rate.
\end{lemma}

\begin{proof}
We consider the joint process
\begin{equation}
Z_t:=(B^{t+1},M^t)\in\{0,1\}\times\{0,1\},
\end{equation}
where bit $m$ encodes the prior $p_m$.
This is a time-homogeneous Markov chain, since the source transition depends only on $B^{t+1}$ and the measurement and memory update depend only on $B^{t+1}$ and $M^t$.

The transition matrix is then given by
\begin{equation}
K((x,m),(x',n))=
T(x'\mid x)\mathrm{tr}(\rho^{(x)}\Pi^m_n),
\label{eq:one_bit_transition_matrix}
\end{equation}
where $\Pi^m_n$ denotes the POVM element of the Helstrom measurement according to $p_m$ with the outcome associated with the next predictive prior $p_n$, and $T(x'\mid x)$ denotes the source transition probability.
With $u_F$ as the fixed point of the BMI strategy derived in \Cref{lem:1_bit_sufficience}, we propose the following stationary distribution:
\begin{equation}
\pi=
\frac12
\begin{pmatrix}
u_F&1-u_F\\
1-u_F&u_F
\end{pmatrix},
\label{eq:one_bit_stationary_distribution}
\end{equation}
where rows correspond to $B^{t+1}=0,1$ and columns to $M^t=0,1$.

We verify its stationarity by separately considering the conditional marginal distributions of the memory bit.
Suppose that the joint process is distributed according to $\pi$. Then
\begin{equation}
P_\pi(B^{t+1}=0\mid M^t=m)=p_m,
\qquad
P_\pi(M^t=m)=\frac12.
\end{equation}
Given $M^t=m$ and the respective measurement outcome $n$, the predicted probability of $B^{t+2}=0$ is $p_n$, which is also the prior encoded by the next stored memory value.
Consequently,
\begin{equation}
P_\pi(B^{t+2}=0\mid M^{t+1}=n)=p_n.
\label{eq:conditional_preservation}
\end{equation}

It remains to show that the memory bit remains uniformly distributed.
By plugging in the definition of the Helstrom operator, we get
\begin{align}
    P(M^{t+1}=0)&=\frac12\mathrm{tr}(\rho_{A^\mathrm{in}_t|M^t=0}\Pi^0_0)+\frac12\mathrm{tr}(\rho_{A^\mathrm{in}_t|M^t=1}\Pi^1_0)\\
    &=\frac12,
\end{align}
because the symmetry of the problem statement implies $\mathrm{tr}(\rho_{A^\mathrm{in}_t|M^t=1}\Pi^1_0)=\mathrm{tr}(\rho_{A^\mathrm{in}_t|M^t=0}\Pi^0_1)$.

Together with the preservation of the conditional beliefs, this proves
\begin{equation}
\pi K=\pi.
\end{equation}

We next show that the stationary distribution is unique and
that the joint process converges to it.

For $0<q<1$, both source transitions have strictly positive
probability and both measurement outcomes have strictly positive probability for either emitted state.
Therefore
\begin{equation}
K(z,z^{t+1})>0
\qquad
\forall z,z^{t+1}\in\{0,1\}\times\{0,1\},
\end{equation}
the transition matrix is strictly positive.
The finite-state Markov chain is therefore irreducible and aperiodic with a unique stationary distribution.
Its distribution converges to that stationary distribution from any initial condition.
\end{proof}
    
    We now have the necessary prerequisites to prove \Cref{thm:optimal_strategy}.
    \begin{proof}
    We first prove the theorem for $0<\cos^2\theta<1$. 
    For a given current prior, there always exist $x_i$ such that
    \begin{align}
        H(B^{t+1}|M^{t+1})=\sum_i\lambda_iP(x_i),
        \qquad
        H(A^\mathrm{in}_{t+1}|M^{t+1})_\rho=\sum_i\lambda_iQ(x_i)
    \end{align}
    holds for the entropies of the latent state and next quantum input because of the direct-sum property of the quantum entropy \cite[Chapter~7.2.1]{khatri2020principles}.
    \par
    Since the functions $P(x)$ and $Q(x)$ are continuous, there is a point $x^*$ such that
    \begin{equation}
        P(x^*)=\sum_i\lambda_iP(x_i)=H(B^{t+1}|M^{t+1})
    \end{equation}
    and also a point $x^*_q$ for which
    \begin{equation}
        Q(x_q^*)=\sum_i \lambda_iQ(x_i)=H(A^\mathrm{in}_{t+1}|M^{t+1})_\rho,
    \end{equation}
    with $x_i=\bar{r}_i$. 
    For \(q=1/2\), \(Q\) is constant, so the conditional entropy of the next input is independent of the measurement. 
    In this case, the measurement outcome provides no predictive information about the next latent state, and every measurement leads to the same, globally optimal, work extraction. 
    We therefore assume \(q\ne1/2\) in the following convexity argument.
    For $0\leq z\leq\ln 2$, define the function 
    \begin{equation}
        G(z)\coloneqq Q\circ P^{-1}(z),
    \end{equation}
    where $P^{-1}(z)$ denotes the inverse of $P(x)$ and $G$ is increasing and convex due to
    \begin{equation}
    G'(z)=\frac{Q'(P^{-1}(z))}{P'(P^{-1}(z))}\geq0
    \end{equation}
    and
    \begin{equation}
    G''(z)=\frac{Q''(P^{-1}(z))P'(P^{-1}(z))-Q'(P^{-1}(z))P''(P^{-1}(z))}{(P'(P^{-1}(z)))^3}\geq0,
    \end{equation}
    because with $P^{-1}(z)=x$
    \begin{align}
        \frac{Q''(x)P'(x)-Q'(x)P''(x)}{(P'(x))^3}&\geq0\\
        \Leftrightarrow  \frac{Q''(x)}{Q'(x)}&\geq\frac{P''(x)}{P'(x)}.
    \end{align}
    Since these functions are continuous on $[0,\ln 2]$, convexity extends to the closed interval.
    Note that for $0\leq a\leq1$ and $0\leq v\leq1$ the functions
    \begin{equation}
    C(z,a)\coloneqq P(aP^{-1}(z)),
        \qquad
    N(z,v)\coloneqq P(v(1-v)+(1-2v)^2P^{-1}(z))
    \label{eq:additional_funcdefs}
    \end{equation}
    are also nondecreasing and convex in the first argument, as they are special cases of $G(z)$ for specific $\theta$ and $q$.
    Using Lemma \ref{lem:increasing_trafo}, we get
    \begin{equation}
        \frac{P''(x)}{P'(x)}\leq\frac{Q''(x)}{Q'(x)}=\frac{P''((1-\cos^2\theta)(q(1-q)+(1-2q)^2x))}{P'((1-\cos^2\theta)(q(1-q)+(1-2q)^2x))}(1-\cos^2\theta)(1-2q)^2.
    \end{equation}
    Then Jensen's inequality can be applied:
    \begin{align}
        G(P(x^*))&\leq \sum_i \lambda_iG(P(x_i))\\
       \Rightarrow Q(x^*)&\leq \sum_i\lambda_iQ(x_i)\\
       \Rightarrow x^*&\leq x^*_q.
    \end{align}
    It is known that $x^*$ is minimal for the MI measurement since $P(x^*)=H(B^{t+1}|M^{t+1})$ and $P(\cdot)$ is an increasing function. 
    Additionally, the MI measurement and Helstrom measurement coincide in the case of distinguishing between two pure states \cite{levitin1995optimal}. Together with $r_0=1-r_1\Rightarrow x_0=x_1$ holding for the Helstrom measurement, as proven in lemma \ref{lem:symmetry of helstrom posteriors}, we get $x^*_H:=x^*=x^*_q$.
    For any other measurement, we have $x^*_H\leq x^*\leq x^*_q$. 
    Recalling that $Q(x)$ is increasing for all physically accessible $x$, it follows that $H(A^\mathrm{in}_{t+1}|M^{t+1})_{\rho}$ is minimal for the Helstrom measurement, optimizing the quantum discord. For related work in state discrimination, see \cite{katz2024optimal}.

    To determine whether the BMI strategy is also globally optimal, we investigate alternate strategies. 
    For any strategy, we can write through conditioning decreasing entropy, \Cref{lem:hel_majority} and Jensen's inequality
    \begin{align}
        H(B^{t+1}\mid M^{t+1})&\geq H(B^{t+1}\mid M^t,M^{t+1}) \\
        &\geq\sum_m p(M^t=m)C\left(H(B^{t+1}\mid M^{t}=m),\cos^2\theta\right)\\
        &\geq C\left(H(B^{t+1}\mid M^{t}),\cos^2\theta\right).
    \end{align}
    Here, the BMI strategy reaches equality through the symmetry of Helstrom priors and because it determines the prior fully through its current memory state, so conditioning on additional memories does not change the entropy of the hidden state.
    The latent state update of the source can be written as
    \begin{equation}
        p(B^{t+2}=0\mid M^{t+1}=m)=(1-2q)p(B^{t+1}=0\mid M^{t+1}=m)+q.
    \end{equation}
     After some algebra, this leads to $H(p(B^{t+2}\mid M^{t+1}=m))=N(H(p(B^{t+1}\mid M^{t+1}=m)), q)$. Jensen's inequality and monotonicity then imply
    \begin{align}
        H(B^{t+2}\mid M^{t+1})&=\sum_m p(M^{t+1}=m)N\left(H(B^{t+1}\mid M^{t+1}=m),q\right)\\
        &\geq N\left(H(B^{t+1}\mid M^{t+1}),q\right)\\
        &\geq N\left(C\left(H(B^{t+1}\mid M^{t}),\cos^2\theta\right),q\right).
        \label{eq:strat_comparison}
    \end{align}
    Because we have symmetric priors with equal entropy for all $t$ under the BMI strategy, and the BMI strategy implements the Helstrom measurement, it attains equality in \cref{eq:strat_comparison}. 
    Starting from equal initial conditions and because $N$ and $C$ are increasing and convex in their first arguments, the BMI strategy thus minimizes $H(B^{t+1}\mid M^{t})$ in every time step when compared to any other strategy. 
    Using \cref{eq:convenient_work_extraction}, $H(A^\mathrm{in}_{t}\mid M^{t})_\rho$ can be written in terms of the function $C(z,1-\cos^2\theta)$, when $z=H(B^{t+1}\mid M^{t})$.
    Consequently, it also attains equality in
    \begin{align}
        H(A^\mathrm{in}_{t}\mid M^{t})_\rho&=\sum_m p(M^t=m)C\left(H(B^{t+1}\mid M^{t}=m),1-\cos^2\theta\right)\\
        &\geq C\left(H(B^{t+1}\mid M^{t}),1-\cos^2\theta\right)
    \end{align}
    in every time step.
    It suffices to optimize over thermalizing CQ transducers, since replacing the outputs by independent thermal states preserves the
    memory dynamics and can only increase the mean work value.
    This proves that the BMI strategy maximizes 
    \begin{equation}
        w(\tau,\sigma)=\ln2-\cesaro{H(A^\mathrm{in}_t\mid M^t)}_t
    \end{equation}
    over all possible CQ transducers, where equivalence to the work value is through rewriting the upper-gap identity \cref{eq:predictive-work-balance} using expressions from Appendix~\ref{app:pg-identities}.
    Lemma~\ref{lem:1_bit_sufficience} gives the following fixed-point priors for $0\leq q\leq1$ and $\cos^2\theta<1$:
    \begin{equation}
        \{p_0,p_1\}=\{\frac{1}{2}\pm\frac{1}{2}\sqrt{\frac{(1-2q)^2(1-\cos^2\theta)}{1-(1-2q)^2\cos^2\theta}}\}.
        \label{eq:fixed_point_ps}
    \end{equation}

    Plugging this fixed point prior into \cref{eq:convenient_work_extraction} gives an explicit formula for the average per step work extraction achieved by the BMI strategy.
    It follows from \Cref{lem:one_bit_convergence} that a transducer with a 1-bit memory that implements the Helstrom measurements corresponding to the fixed points $p_0$ and $p_1$ extracts the same work asymptotically as a transducer implementing the full BMI strategy for $0<q<1$, $q\neq1/2$, and $0<\cos^2\theta<1$.

    For $\cos^2\theta=1$, the source emits the same pure state at every time step.
    The entropy in \cref{eq:convenient_work_extraction} is thus $0$ for all possible priors $u$ and switching probabilities $q$. 
    The BMI strategy is thus optimal in this case, and no memory is needed to implement the optimal CQ transducer. 
    For $\cos^2\theta=0$ and any $q$, the emitted states are distinguishable with success probability 1, and thus the BMI strategy can always determine the latent state of the source with certainty. 
    Encoding the fixed-point priors in one bit therefore attains the optimum for every $q$.
    
    For $q=1$, the source deterministically switches its latent state in every time step, leading to a string of alternating input states. 
    \Cref{eq:fixed_point_ps} becomes
    \begin{equation}
         \{p_0,p_1\}=\{\frac{1}{2}\pm\frac{1}{2}\sqrt{\frac{1-\cos^2\theta}{1-\cos^2\theta}}\}=\{\frac12\pm\frac12\},
    \end{equation}
    while the Helstrom POVM projector corresponds to the output state when $p_m=0,1$.
    The Bayesian update (\cref{eq:Bayesian_update}) then gives asymptotically deterministic switching between the two fixed point priors through the environment update $u=(1-2q)r_\pm+q=1-r_\pm$. 
    This can also be achieved with one bit. 
    For $q=0$, there is no switching, and the same pure state is emitted by the source at every time. 
    \Cref{eq:fixed_point_ps} once again becomes
    \begin{equation}
         \{p_0,p_1\}=\{\frac{1}{2}\pm\frac{1}{2}\sqrt{\frac{1-\cos^2\theta}{1-\cos^2\theta}}\}=\{\frac12\pm\frac12\},
    \end{equation}
   while the Helstrom POVM projector corresponds to the output state when $p_m=0,1$.
    The difference from the \(q=1\) case is that the latent state remains constant rather than alternating, so the prior is asymptotically time-invariant rather than alternating. 
    By assigning the measurement outcome orthogonal to the predicted state to the opposite latent state, incorrect predictions are corrected with nonzero probability at each step, while correct predictions are never lost. The one-bit BMI transducer therefore almost surely reaches correct synchronization with the source.
    This guarantees convergence to the correct asymptotic behavior, and can similarly be applied to the case of $q=1$, modulo a deterministic flip in each time step. 
    This completes the proof of \Cref{thm:optimal_strategy} for $0\leq q\leq1$ and $0\leq\cos^2\theta<1$.

    \end{proof}

 \section{One-Step-Lookahead and Quantum Discord}
\label{apx:discord}
For a given source $\rho_{\bm{A}^{\mathrm{in}}}$ and CQ transducer, conditioning on the classical memory value $M^t=m^t$ yields a prediction for the next input systems $A^\mathrm{in}_{t, t+1}$. The conditional state is given, up to normalization, by
\begin{align}
\label{eq:disc_mem}
    \rho_{A^\mathrm{in}_{t, t+1}\mid m^t}
    \propto
    \operatorname{Tr}_{M^tA^\mathrm{out}_{0:t}A^\mathrm{in}_{t+2:T}}
    \!\left[
        \Pi^{m^t}_{M^t}
        \rho_{M^tA^\mathrm{out}_{0:t}A^\mathrm{in}_{t:T}}
    \right].
\end{align}
The discord of the conditional bipartite state in \cref{eq:disc_mem} is given by \cite{henderson2001classical, ollivier2001quantum,modi2012classical-quantum}
\begin{equation}
\label{eq:q_discord}
    D(A^\mathrm{in}_{t+1}\mid A^\mathrm{in}_{t})=\min_{\{\Pi_{a^\mathrm{in}_{t}}\}}
\sum_{a^\mathrm{in}_{t}} p_{a^\mathrm{in}_{t}}\,H(A^\mathrm{in}_{t+1}\mid a^\mathrm{in}_{t})_{\rho}-H(A^\mathrm{in}_{t+1}\mid A^\mathrm{in}_{t})_{\rho},
\end{equation}
where the expected entropy of system $A^\mathrm{in}_{t+1}$ is minimized over all POVMs $\{\Pi_{a^\mathrm{in}_{t}}\}$ acting on $A^\mathrm{in}_{t}$. 
The operational consequence for a short planning horizon is stated in the following corollary: 
\begin{corollary}
\label{cor:discord}
    Given $M^t$ in state $m^t$ and the corresponding source state $\rho_{A^\mathrm{in}_{t}A^\mathrm{in}_{t+1}\mid m^t}$, a thermalizing CQ transducer maximizes the 1-step-planning criterion at time $t$ by measuring with a POVM
attaining the minimum in the definition of quantum discord $ D(A^\mathrm{in}_{t+1}\mid A^\mathrm{in}_{t})$ and encoding the measurement result in $M^{t+1}$.
\end{corollary}
\begin{proof}
The one-step planning criterion is obtained by replacing
the time average in the first equality in \cref{eq:predictive-work-balance} with the contribution from
the next input. Maximizing this contribution amounts to
maximizing
\begin{equation}
    \ln d_A-H(A_{t+1}^{\mathrm{in}}\mid M^{t+1})_\rho.
\end{equation}
For a given current memory value $m^t$, the second term is precisely the quantity minimized in the definition of the quantum discord (\cref{eq:q_discord}), because $M^{t+1}$ contains the instrument outcome of the transducer's action on $\rho_{A^\mathrm{in}_{t}M^{t}}$. Thus, a POVM
attaining the minimum in \cref{eq:q_discord} maximizes the one-step-lookahead work criterion.
\end{proof}

\section{Proof of Corollary~\ref{cor:one-qubit-advantage}}
\label{apx:one-qubit-advantage}

\begin{proof}
To determine the work gained by deferring the Helstrom measurement,
we compare the predictive information retained before and after
readout of the one-qubit memory. We first show that the readout
reproduces the one-bit BMI dynamics and hence gives the same limiting
memory--input state as the optimal one-bit transducer.

Let $p_0=u_F$ and $p_1=1-u_F$ be the two fixed limiting priors used by the
one-bit BMI transducer of \Cref{thm:optimal_strategy}. When its
memory bit is $m$, the one-bit BMI  transducer assigns probabilities $p_m$ and
$1-p_m$ to the input states $\rho^{(0)}$ and $\rho^{(1)}$,
respectively.
It measures the input with the corresponding Helstrom projectors
$\{\Pi_n^m\}_{n=0,1}$, with the outcomes labeled so that outcome $n$
selects the prior $p_n$ for the next input.  The mean input state for this prior is
\begin{align}
    \bar{\rho}_m=p_m\rho^{(0)}+(1-p_m)\rho^{(1)}. \label{eq:mean_expected_state}
\end{align}

For the one-qubit implementation, we choose for each $m$ an
orthonormal basis $\{\ket{\Pi_n^m}\}_{n=0,1}$ such that
$\Pi_n^m=\ket{\Pi_n^m}\bra{\Pi_n^m}$. We fix the relative phase
of the two basis vectors by requiring
\begin{equation}
  \bra{\Pi_0^m}\bar{\rho}_m\ket{\Pi_1^m} \geq 0, \qquad m=0,1.
  \label{eq:one-qubit-phase-convention}
\end{equation}

The thermalizing one-qubit BMI transducer shown in
\Cref{fig:perturbed_coin_combined_comparison}(b) reads its memory qubit $M^t$ in the computational basis, obtaining $Y_t=m$. To defer the Helstrom measurement until the next step, it rotates
the current input from the Helstrom basis selected by $m$ to the
computational basis via $R_m=\sum_y\ket{y}\bra{\Pi^m_y}$ and stores
the rotated qubit as its new memory. It emits an independent
maximally mixed output. Its transition map acts on operators on $M^t A_t^{\mathrm{in}}$ as
\begin{equation}
X \longmapsto
  \left(\sum_{m=0}^1
    R_m\bra{m}X\ket{m}_{M^t}R_m^\dagger
  \right)\otimes\pi_A .
\end{equation}

Given $B^{t+1}=x$, the current input is $\rho^{(x)}$ and the next
latent state is $x'$ with probability $T(x'\mid x)$. If the memory
readout is $Y_t=m$, the transducer stores $R_m\rho^{(x)}R_m^\dagger$
in $M^{t+1}$. Thus
\begin{align}
  &\Pr(B^{t+2}=x',Y_{t+1}=n\mid B^{t+1}=x,Y_t=m) \nonumber\\
  &\quad= T(x'\mid x)\bra{n}R_m\rho^{(x)}R_m^\dagger\ket{n}
  \nonumber\\
  &\quad= T(x'\mid x)\bra{\Pi_n^m}\rho^{(x)}\ket{\Pi_n^m}.
\end{align}
This is precisely the entry of the one-bit BMI transition matrix
$K$ in \eqref{eq:one_bit_transition_matrix} for a source transition
from $x$ to $x'$ and a memory update from prior $p_m$ to prior $p_n$.
Thus, by \Cref{lem:one_bit_convergence}, the joint distribution of
the latent state $B^{t+1}$ and the readout bit $Y_t$ converges to
$\pi$ in \eqref{eq:one_bit_stationary_distribution}.

Conditional on
$B^{t+1}=x$ and $Y_t=m$, the joint state of the updated memory
$M^{t+1}$ and the next input $A_{t+1}^{\mathrm{in}}$ is
\[
  R_m\rho^{(x)}R_m^\dagger
  \otimes \sum_{x'}T(x'\mid x)\rho^{(x')}.
\]
Averaging these conditional states with the stationary probabilities
gives the limiting joint state, which we denote by $\rho_{MA}$.

Let $Y$ denote the computational-basis readout of $M$ in $\rho_{MA}$.
Column $m$ of $\pi$ gives the joint probabilities of readout $m$
with latent states $0$ and $1$, namely $p_m/2$ and $(1-p_m)/2$,
respectively. Their sum gives $P_\pi(Y=m)=1/2$. Thus reading out $M$ in $\rho_{MA}$ gives the
limiting memory--input state of the optimal one-bit BMI transducer,
\begin{equation}
  \rho_{YA}
  = \frac{1}{2}\sum_{m=0}^1 \ket{m}\bra{m}\otimes\bar{\rho}_m. \label{eq:one-qubit-readout-state}
\end{equation}
The conditional input states $\bar{\rho}_0$ and $\bar{\rho}_1$ are distinct
because $p_0\ne p_1$ and $\rho^{(0)}\ne\rho^{(1)}$.

We now show that reading out the memory qubit necessarily
discards predictive information. Under the limiting distribution $\pi$, the
mean state of $A_t^{\mathrm{in}}$ given $Y_t=m$ is
$\bar{\rho}_m$ as given in \cref{eq:mean_expected_state}.
This state does not commute with the corresponding Helstrom operator
$D_m=p_m\rho^{(0)}-(1-p_m)\rho^{(1)}$, since
\begin{equation}
    [\bar{\rho}_m,D_m]
    =-2p_m(1-p_m)[\rho^{(0)},\rho^{(1)}]
    \neq 0,
\end{equation}
where we have used $0<p_m<1$ and the noncommutativity
of distinct, nonorthogonal pure states.
As recalled in \Cref{lem:symmetry of helstrom posteriors}, the
Helstrom basis $\{\ket{\Pi_n^m}\}_{n=0,1}$ is an eigenbasis of $D_m$.
Since $[\bar{\rho}_m,D_m]\ne 0$ and $\bar{\rho}_m$ is Hermitian,
its off-diagonal entries in this basis are nonzero.
Using $R_m\ket{\Pi_n^m}=\ket{n}$ and the phase convention in
\eqref{eq:one-qubit-phase-convention}, we therefore obtain
\begin{equation}
    \bra{0}R_m\bar{\rho}_mR_m^\dagger\ket{1}
    =\bra{\Pi_0^m}\bar{\rho}_m\ket{\Pi_1^m}
    >0, \qquad m=0,1. \label{eq:positive-rotated-coherence}
\end{equation}
Since $P_\pi(Y_t=m)=1/2$, averaging the two conditional stored
states gives the limiting memory state
\begin{equation}
    \rho_M=\frac12\sum_{m=0}^1 R_m\bar{\rho}_mR_m^\dagger.
\end{equation}
Its off-diagonal entry is
\begin{equation}
    c\coloneqq\bra{0}\rho_M\ket{1}
    =\frac12\sum_{m=0}^1
    \bra{0}R_m\bar{\rho}_mR_m^\dagger\ket{1}>0,
\end{equation}
where each summand is positive by \cref{eq:positive-rotated-coherence}.
The diagonal entries are the probabilities of the computational-basis
readout, $\bra{y}\rho_M\ket{y}=P_\pi(Y=y)=1/2$ for $y=0,1$.
Thus, in the computational basis,
\begin{align}
 \rho_M=
    \begin{pmatrix}
        1/2 & c\\
        c & 1/2
    \end{pmatrix}
    = I_M/2+cX_M,
    \end{align}
where $X_M$ is the Pauli $X$ operator.

The computational-basis readout $Y$ of $M$ satisfies
$I(A;Y)\leq I(A;M)$ by data processing. If equality held, this
readout would retain all the mutual information between $A$ and $M$.
The minimum loss of mutual information over measurements on $M$,
which defines the discord $D(A\mid M)$, would therefore be zero
\cite[Eqs.~(2)--(3)]{ferraro2010almost}.
A state with zero discord for measurements on $M$ has the form
$\rho_{MA}=\sum_j q_j P_j\otimes\sigma_j$, where the $P_j$ are
mutually orthogonal rank-one projectors on $M$ and the $\sigma_j$
are states on $A$. Its marginal is $\rho_M=\sum_j q_jP_j$, so
$[\rho_M\otimes I_A,\rho_{MA}]=0$
\cite[Eq.~(6) and Proposition~1]{ferraro2010almost}.
Thus, to prove $I(A;Y)<I(A;M)$, it suffices to show that a matrix element of this commutator is nonzero.
Using $\rho_M=I_M/2+cX_M$, we obtain
\begin{align}
    \bra{0}_M[\rho_M\otimes I_A,\rho_{MA}]\ket{1}_M
    &=c\bra{0}_M[X_M\otimes I_A,\rho_{MA}]\ket{1}_M
    \nonumber\\
    &=c\bigl(
        \bra{0}_M(X_M\otimes I_A)\rho_{MA}\ket{1}_M
        \nonumber\\
    &\qquad
        -\bra{0}_M\rho_{MA}(X_M\otimes I_A)\ket{1}_M
    \bigr)
    \nonumber\\
    &=c\bigl(
        \bra{1}_M\rho_{MA}\ket{1}_M
        -\bra{0}_M\rho_{MA}\ket{0}_M
    \bigr)
    \nonumber\\
    &=\frac{c}{2}(\bar{\rho}_1-\bar{\rho}_0)\neq 0.
\end{align}
The last equality uses
$\bra{y}_M\rho_{MA}\ket{y}_M=\bar{\rho}_y/2$, as follows from
the readout state in \cref{eq:one-qubit-readout-state}.
The inequality follows from $c>0$ and
$\bar{\rho}_0\neq\bar{\rho}_1$.

By convergence of the memory--input states and continuity of mutual
information, the time-averaged predictive information is $I(A;M)$
for the one-qubit BMI transducer $\tau_{\mathrm{1q}}$ and $I(A;Y)$ for the one-bit BMI transducer. The latter attains the CQ optimum by
\Cref{thm:optimal_strategy}. By the first equality in \cref{eq:predictive-work-balance}, the
common memoryless contribution $w_{\mathrm{ml}}(\sigma)$ cancels
when we subtract the one-bit work value from the one-qubit work
value. Thus
\begin{align}
    \Delta w
    &\coloneqq w(\tau_{\mathrm{1q}},\sigma)
      -\max_{\tau\in\mathcal T_{\mathrm{CQ}}}w(\tau,\sigma)
    \nonumber\\
    &=I(A;M)-I(A;Y)>0.
\end{align}
\end{proof}

\end{document}